\documentclass[a4paper,11pt]{article}
\pdfoutput=1 

\usepackage{jheppub} 

\usepackage[T1]{fontenc}

\usepackage{float}
\usepackage{amsmath}
\usepackage{amssymb}
\usepackage{bm}
\usepackage{pbox}
\usepackage{placeins}
\usepackage{graphicx}
\usepackage[T1]{fontenc}
\usepackage{footnote}
\usepackage{pdfpages}
\usepackage{hhline}
\usepackage{multirow}
\usepackage{multicol}
\usepackage{enumitem}
\usepackage{slashed}
\usepackage{orcidlink}
\usepackage{booktabs}
\usepackage{cancel}
\allowdisplaybreaks

\usepackage{tikz}
\usepackage[compat=1.0.0]{tikz-feynman}

\usetikzlibrary{patterns}

\newcommand{\beqa}{\begin{eqnarray}}
\newcommand{\eeqa}{\end{eqnarray}}

\newcommand{\zt}{\mathbb{Z}_2}
\newcommand{\uo}{U(1)}
\newcommand{\cba}{c_{\beta-\alpha}}
\newcommand{\sba}{s_{\beta-\alpha}}
\newcommand{\tb}{t_{\beta}}
\newcommand{\lf}{\lambda_5}

\title{Distinguishing $U(1)$ from $\mathbb{Z}_2$ symmetry in the two-Higgs-doublet model}

\author[a]{Thomas Admiral,\footnote{Current address: School of Mathematics and Statistics, Carleton University, Ottawa, Canada.}}
\author[a]{Benjamin Lemieux,}
\author[a,b]{Heather E. Logan\,\orcidlink{0000-0002-0004-8675},}
\author[a,b]{Zach Saunders\,\orcidlink{0009-0002-6024-8342},}
\author[a,c]{and Drona Vatsyayan\,\orcidlink{0000-0002-6868-3237}}

\affiliation[a]{Department of Physics, Carleton University, Ottawa, ON K1S 5B6, Canada}
\affiliation[b]{Ottawa-Carleton Institute for Physics, Carleton University, Ottawa, Ontario K1S 5B6, Canada}
\affiliation[c]{Arthur B. McDonald Canadian Astroparticle Physics Research Institute, 64 Bader Lane, Queen's University, Kingston, ON K7L 3N6, Canada}

\emailAdd{logan@physics.carleton.ca}
\emailAdd{zachsaunders@cmail.carleton.ca}
\emailAdd{drona@physics.carleton.ca}

\abstract{We identify the observables that can be used to distinguish the two-Higgs-doublet model (2HDM) with a softly-broken $\mathbb{Z}_2$ symmetry from the more constrained version with a softly-broken $U(1)$ symmetry in the scalar potential.  At large $\tan\beta$, the mass splitting between the CP-even and -odd heavy neutral Higgs bosons distinguishes the models. At small $\tan\beta$, the mass spectrum is less distinctive and distinguishing the models requires measuring at least one trilinear Higgs coupling. We show that the couplings involving at least two heavy Higgs bosons have the strongest dependence on the parameter that distinguishes the two models.}

\makeatletter
\gdef\@fpheader{}
\makeatother

\begin{document}
\maketitle
\flushbottom

%%%%%%%%%%%%%%%%%%%%%%%%%%%
\section{Introduction}
\label{sec:intro}

Two-Higgs-doublet models (2HDMs)~\cite{Lee:1973iz,Branco:2011iw} are among the simplest and best-motivated extensions of the Standard Model (SM).  The most popular versions of the 2HDM impose natural flavour conservation~\cite{Glashow:1976nt,Paschos:1976ay}, whereby invariance of the Lagrangian under a $\zt$ symmetry (which may be softly broken by a dimension-two term in the scalar potential) ensures the absence of tree-level flavour-changing neutral Higgs couplings.  The same flavour phenomenology can be obtained by promoting the $\zt$ symmetry to a $\uo$ symmetry~\cite{Wilczek:1977pj,Weinberg:1977ma,Ferreira:2010ir}, which further restricts the scalar potential by eliminating one of the quartic couplings.  

The $\uo$-symmetric 2HDM without explicit soft breaking was first introduced by Weinberg and Wilczek as the original implementation of the QCD axion~\cite{Wilczek:1977pj,Weinberg:1977ma}, in which the $\uo$ symmetry is the Peccei-Quinn symmetry~\cite{Peccei:1977hh}. Without explicit breaking, the physical pseudoscalar $A^0$ becomes the axion and would be massless without the (tiny) anomalous mass generated by QCD; this version of the model has long since been excluded~\cite{Ellis:1978my}.  The phenomenological problems can be solved within the Higgs sector by allowing the $\uo$ to be softly broken by a dimension-two term in the potential, thereby giving $A^0$ a mass. This model emerges as the effective Higgs sector of the Dine-Fischler-Srednicki-Zhitnitsky (DFSZ) invisible axion model~\cite{Zhitnitsky:1980tq,Dine:1981rt}, in which the soft breaking term in the 2HDM potential is generated by the high-scale breaking of the Peccei-Quinn symmetry.

The softly-broken $\uo$-symmetric 2HDM (hereafter the U2HDM) has the interesting feature of being free from explicit or spontaneous CP violation~\cite{Ferreira:2010hy}, and this feature is protected to all orders under renormalization due to the $\uo$ symmetry~\cite{Pilaftsis:1998pe,deLima:2024hnk,deLima:2024lfc}.  By contrast, the scalar potential of the softly-broken $\zt$-symmetric 2HDM (hereafter the Z2HDM) cannot strictly be prevented from violating CP because of radiative effects involving the CP-violating Yukawa matrices~\cite{Fontes:2021znm,deLima:2024hnk,deLima:2024lfc}, though such CP-violation can be tuned to be very small.  It will therefore be of great interest to determine which of these scalar potentials is realized if the additional scalars of a 2HDM are discovered without clear signs of CP or flavour violation.  
 
To our knowledge, up to now the only dedicated study of the pure U2HDM's phenomenology was performed by Bhattacharyya et al.\ in Ref.~\cite{Bhattacharyya:2013rya}, which performed parameter scans of the heavy Higgs boson masses and the SM-like Higgs boson decay widths in the alignment limit~\cite{Craig:2013hca,Carena:2013ooa} subject to precision electroweak constraints and perturbative unitarity and boundedness-from-below of the scalar potential. Several papers have considered extensions of the U2HDM.
The model has been employed to explain neutrino masses and dark matter in radiative seesaw models in Ref.~\cite{Hagedorn:2018spx}, and a version with hard breaking of the $\uo$ symmetry via flavour violation in order to accommodate the muon anomalous magnetic moment ($g-2$) was studied in Ref.~\cite{Li:2018aov}.
Further, if the $\uo$ symmetry of the U2HDM is gauged and then spontaneously broken, constraints on the associated $Z'$ gauge boson need to be taken in account in addition to the 2HDM constraints. These gauged models have been studied extensively for the associated Higgs phenomenology~\cite{Ko:2012hd,Ko:2013zsa}, collider constraints~\cite{Camargo:2018klg,Aguilar-Saavedra:2022rvy,Banik:2023ecr,Lou:2025wkc}, flavour anomalies~\cite{Crivellin:2015lwa,Bian:2017rpg,Nomura:2020kcw}, neutrino masses~\cite{Cai:2018upp,Camargo:2018uzw,Bertuzzo:2018ftf}, dark matter~\cite{Ko:2014uka,Nomura:2017wxf,Chen:2019pnt,Nomura:2019wlo} and their interplay~\cite{Dias:2021lmf,Okada:2020cvq}.
Finally, the same scalar potential as in the U2HDM was obtained through imposition of a softly-broken $\mathbb{Z}_3$ symmetry in models designed to generate the CKM phase through spontaneous CP violation~\cite{Ferreira:2011xc,Ferreira:2019aps}.

Our goal in this paper is to identify the observables that allow the U2HDM and Z2HDM to be distinguished experimentally.  Since the parameter space of the U2HDM is a subset of that of the Z2HDM, the Z2HDM can never be fully excluded in favour of the U2HDM; we instead focus on constraining the Z2HDM parameter $\lambda_5$, which is zero in the U2HDM and quantifies the hard breaking of the global $\uo$ to $\zt$ in the scalar potential.  To this end, inspired by Ref.~\cite{Arco:2020ucn}, we introduce an \emph{alternative physical basis} that isolates $\lambda_5$.\footnote{We define our notation in the next section.} 
We identify two classes of physical observables, which provide sensitivity to $\lambda_5$ in two complementary regions of $\tan\beta$:
\begin{itemize}
\item The mass splitting between the heavy CP-even and CP-odd neutral Higgs bosons, $m_H - m_A$.  In the U2HDM, this splitting is nearly always positive and is strongly suppressed at large $\tan\beta$ (this was first pointed out in Refs.~\cite{Bhattacharyya:2013rya,Li:2018aov}).  The Z2HDM imposes neither of these restrictions, allowing the models to be distinguished by mass measurements if measurements of heavy Higgs couplings to fermions indicate that $\tan\beta$ is large.
\item Trilinear Higgs couplings,\footnote{A detailed numerical study of trilinear Higgs couplings involving one or two heavy Higgs bosons in the Z2HDM was performed in Ref.~\cite{Arco:2020ucn,Arco:2022xum} and a first analysis of their measurement prospects at the High-Luminosity run of the CERN Large Hadron Collider was performed in Ref.~\cite{Arco:2022lai}.
}  especially those involving at least two heavy Higgs bosons.  These couplings depend directly on the parameter $\lambda_5$, which can be large in the Z2HDM at small $\tan\beta$ even when the Higgs masses are consistent with the restrictions of the U2HDM, again allowing the models to be distinguished in the small $\tan\beta$ regime. 
\end{itemize}
Since our analysis of scalar-potential observables depends only on the structure of the Higgs-sector scalar potential, it will also apply to extensions of the U2HDM.

This paper is organized as follows.  In Sec.~\ref{sec:models} we review the $\zt$-symmetric and $\uo$-symmetric versions of the 2HDM, establish our notation, and summarize the theoretical constraints. In Sec.~\ref{sec:param} we examine the parameter space of the two models, focusing on the mass spectrum and the trilinear Higgs couplings. We perform numerical scans subject to theoretical and experimental constraints and highlight the dependence of the various observables on the parameter that distinguishes the two models. We also highlight the importance of an accurate measurement of the deviation of the light SM-like Higgs boson from the SM limit for a reliable parameter extraction from the trilinear couplings.
We conclude in Sec.~\ref{sec:res}.  A few mathematical details are given in the appendices.

%%%%%%%%%%%%%%%%%%%%%%%%%%%%%%%%%%%%%%%%%%%%
\section{The Models}
\label{sec:models}

The models that we consider consist of the SM extended by a complex $SU(2)_L$ scalar doublet with hypercharge one.\footnote{We normalize the hypercharge according to $Q = T^3 + Y/2$.} Thus, the models contain two complex scalar doublets $\Phi_1$ and $\Phi_2$, and are then distinguished by the choice of scalar potential parameters and their Yukawa couplings to the SM leptons and quarks. The most general gauge invariant scalar potential (adopting the parameterization of Ref.~\cite{Gunion:2002zf}) is given by 
\begin{eqnarray}
	V_{\rm 2HDM} &=& m_{11}^2 \Phi_1^{\dagger} \Phi_1 + m_{22}^2 \Phi_2^{\dagger} \Phi_2
	- \left[ m_{12}^2 \Phi_1^{\dagger} \Phi_2 + {\rm h.c.} \right] \nonumber \\
	&& + \frac{1}{2} \lambda_1 \left( \Phi_1^{\dagger} \Phi_1 \right)^2 
	+ \frac{1}{2} \lambda_2 \left( \Phi_2^{\dagger} \Phi_2 \right)^2 
	+ \lambda_3 \left( \Phi_1^{\dagger} \Phi_1 \right) \left( \Phi_2^{\dagger} \Phi_2 \right)
	+ \lambda_4 \left( \Phi_1^{\dagger} \Phi_2 \right) \left( \Phi_2^{\dagger} \Phi_1 \right) 
		\nonumber \\
	&& + \left[ \frac{1}{2} \lambda_5 \left( \Phi_1^{\dagger} \Phi_2 \right)^2 + \lambda_6 \left(\Phi_1^{\dagger} \Phi_1\right)\left(\Phi_1^{\dagger} \Phi_2\right) + \lambda_7 \left(\Phi_2^{\dagger} \Phi_2\right)\left(\Phi_1^{\dagger} \Phi_2\right)
	+ {\rm h.c.} \right],
	\label{eq:V-2HDM}
\end{eqnarray}
where $m_{11}^2$, $m_{12}^2$, $\lambda_1$ $\lambda_2$, $\lambda_3$, and $\lambda_4$ are real while $m_{12}^2$, $\lambda_5$, $\lambda_6$, and $\lambda_7$ can, in general, be complex, and h.c.\ stands for Hermitian conjugate. After electroweak symmetry breaking (EWSB), the Higgs doublets can be written as $\Phi_j = \left( \phi_j^+, (v_j + \phi_j^{0,r} + i \phi_j^{0,i})/\sqrt{2} \right)^T$, where $v_j$ denotes the vacuum expectation value (VEV).

In order to avoid tree-level flavour-changing neutral Higgs coupling, a $\zt$ symmetry is imposed upon the scalar potential~\cite{Glashow:1976nt,Paschos:1976ay}.\footnote{For a review of the symmetries of the 2HDM, see Refs.~\cite{Ferreira:2008zy,Ferreira:2020ana}.}  The $\zt$ symmetry can be chosen as $\Phi_1 \to - \Phi_1$, $\Phi_2 \to \Phi_2$.  This forbids the $\lambda_6$, $\lambda_7$, and $m_{12}^2$ terms; we retain $m_{12}^2$ by allowing the $\zt$ symmetry to be softly broken.\footnote{This soft breaking is necessary in order for the model to possess a decoupling limit~\cite{Gunion:2002zf}.  Indeed, a recent Bayesian global fit of Higgs measurements, searches, and other constraints indicates that a zero value of $m_{12}^2$ is already excluded in the Type-II, -X, and -Y 2HDMs~\cite{Chowdhury:2017aav}.} The scalar potential of the Z2HDM is thus given by
\begin{eqnarray}
	V_{\rm Z2HDM} &=& m_{11}^2 \Phi_1^{\dagger} \Phi_1 + m_{22}^2 \Phi_2^{\dagger} \Phi_2
	- \left[ m_{12}^2 \Phi_1^{\dagger} \Phi_2 + {\rm h.c.} \right] \nonumber \\
	&& + \frac{1}{2} \lambda_1 \left( \Phi_1^{\dagger} \Phi_1 \right)^2 
	+ \frac{1}{2} \lambda_2 \left( \Phi_2^{\dagger} \Phi_2 \right)^2 
	+ \lambda_3 \left( \Phi_1^{\dagger} \Phi_1 \right) \left( \Phi_2^{\dagger} \Phi_2 \right)
	+ \lambda_4 \left( \Phi_1^{\dagger} \Phi_2 \right) \left( \Phi_2^{\dagger} \Phi_1 \right) 
		\nonumber \\
	&& + \left[ \frac{1}{2} \lambda_5 \left( \Phi_1^{\dagger} \Phi_2 \right)^2
	+ {\rm h.c.} \right].
	\label{eq:V-Z2HDM}
\end{eqnarray}
This model is the basis for most of the experimental and phenomenological work on the 2HDM.  A comprehensive review, including the various types of fermion interactions allowed under natural flavour conservation, can be found in Ref.~\cite{Branco:2011iw}.

Imposing instead a softly-broken global $\uo$ symmetry, e.g., $\Phi_1 \to e^{i \theta} \Phi_1$, $\Phi_2 \to \Phi_2$, eliminates in addition the $\lambda_5$ term, yielding the scalar potential of the U2HDM:
\begin{eqnarray}
	V_{\rm U2HDM} &=& m_{11}^2 \Phi_1^{\dagger} \Phi_1 + m_{22}^2 \Phi_2^{\dagger} \Phi_2
	- \left[ m_{12}^2 \Phi_1^{\dagger} \Phi_2 + {\rm h.c.} \right] \nonumber \\
	&& \! \! \! \! \! \! \! \! \! \! \! \! \! \! \! \! \! \! \! \! + \frac{1}{2} \lambda_1 \left( \Phi_1^{\dagger} \Phi_1 \right)^2 
	+ \frac{1}{2} \lambda_2 \left( \Phi_2^{\dagger} \Phi_2 \right)^2 
	+ \lambda_3 \left( \Phi_1^{\dagger} \Phi_1 \right) \left( \Phi_2^{\dagger} \Phi_2 \right)+ \lambda_4 \left( \Phi_1^{\dagger} \Phi_2 \right) \left( \Phi_2^{\dagger} \Phi_1 \right),
	\label{eq:V-U2HDM}
\end{eqnarray}
where once again $m_{12}^2$ softly breaks the global symmetry. 

In both the U2HDM and Z2HDM, $m_{12}^2$ can be chosen real without loss of generality by an appropriate rephasing of the fields.  In the Z2HDM (but not the U2HDM), this phase reappears in $\lambda_5$, and is physical.  Since observation of CP violation in the scalar sector would therefore unambiguously distinguish the two models, in the rest of this paper we will assume CP conservation in the Z2HDM as well.

The Z2HDM and U2HDM can be further subdivided into four distinct types on the basis of their Yukawa structure, as summarized in Table~\ref{tab:2hdm}.  This is achieved through appropriate assignments of the transformation properties of the right-handed quark and lepton fields under the $\zt$ and $\uo$ global symmetries, respectively.  While it does not affect the scalar potential observables that distinguish the U2HDM from the Z2HDM, the Yukawa structure influences the collider phenomenology and resulting direct-search constraints on the models.  In our numerical analysis we will focus mainly on the Type-I and Type-II versions.

\begin{table}[tb]
    \centering
    \begin{tabular}{c|c|c|c}
    \hline\hline
         Model & $u_R^i$ & $d_R^i$ & $e_R^i$ \\
         \hline
         Type I & $\Phi_2$ & $\Phi_2$ & $\Phi_2$ \\
         Type II & $\Phi_2$ & $\Phi_1$ & $\Phi_1$ \\
         Type X (Lepton-specific) & $\Phi_2$ & $\Phi_2$ & $\Phi_1$ \\
         Type Y (Flipped) & $\Phi_2$ & $\Phi_1$ & $\Phi_2$ \\
         \hline \hline
    \end{tabular}
    \caption{The four types of 2HDM with natural flavour conservation.  The last three columns indicate which Higgs doublet is responsible for generating the mass of up-type quarks, down-type quarks, and charged leptons, respectively.}
    \label{tab:2hdm}
\end{table}
In the following subsections, we will discuss the mass spectrum and theoretical constraints on the 2HDM Lagrangian parameters.

%%%%%%%%%%%%%%%%%%%%%%%%%%%%%%%%%%%%%%%%%%%%
\subsection{Physical Masses and Lagrangian Parameters}
\label{sec:masses}

We begin with the scalar potential in Eq.~(\ref{eq:V-2HDM}), set $\lambda_6 = \lambda_7 = 0$, and require that $m_{12}^2$ and $\lambda_5$ are real. Our Z2HDM is therefore the ``Real'' 2HDM with softly-broken $\zt$ symmetry.  The minimization conditions allow us to eliminate $m_{11}^2$ and $m_{22}^2$ in favour of the VEVs $\langle \Phi_i \rangle = (0, v_i/\sqrt{2})^T$,~\cite{Gunion:2002zf}
\begin{eqnarray}
	m_{11}^2 &=& m_{12}^2 t_{\beta} - \frac{1}{2} v^2 \left[ \lambda_1 c_{\beta}^2 
		+ \lambda_{345} s_{\beta}^2 \right], \nonumber \\
	m_{22}^2 &=& m_{12}^2 t_{\beta}^{-1} - \frac{1}{2} v^2 \left[ \lambda_2 s_{\beta}^2
		+ \lambda_{345} c_{\beta}^2 \right],
    \label{eq:m2ij}
\end{eqnarray}
where $\lambda_{345} = \lambda_3 + \lambda_4 + \lambda_5$, $\tb \equiv \tan\beta = v_2/v_1$, $v^2 = v_1^2 + v_2^2 \simeq (246~{\rm GeV})^2$ is the SM Higgs VEV, and we will use the short notation $s_{\beta} \equiv \sin\beta$, $c_\beta \equiv \cos\beta$ and similarly for other mixing angles.  In terms of the remaining parameters, the physical masses of the pseudoscalar $A^0$ and the charged Higgs boson $H^{\pm}$ are~\cite{Gunion:2002zf}
\begin{eqnarray}
	m_A^2 = \frac{m_{12}^2}{s_{\beta} c_{\beta}} - v^2 \lambda_5, \quad 
	m_{H^\pm}^2 = m_A^2 + \frac{1}{2} v^2 (\lambda_5 - \lambda_4), \label{eq:heavyMassesnotCPEven}
\end{eqnarray}
and the mass-squared matrix for the two CP-even neutral Higgs bosons $h^0$ and $H^0$ is~\cite{Gunion:2002zf}
\begin{equation}
	\mathcal{M}^2 \equiv \left( \begin{array}{cc} \mathcal{M}_{11}^2 & \mathcal{M}_{12}^2 \\
						\mathcal{M}_{12}^2 & \mathcal{M}_{22}^2 \end{array} \right)
		= m_A^2 \left( \begin{array}{cc} s_{\beta}^2 & -s_{\beta} c_{\beta} \\
							-s_{\beta} c_{\beta} & c_{\beta}^2 \end{array} \right)
				+ \mathcal{B}^2,
\end{equation}
where
\begin{equation}
	\mathcal{B}^2 = v^2 \left( \begin{array}{cc} 
		\lambda_1 c_{\beta}^2 + \lambda_5 s_{\beta}^2 &
			(\lambda_3 + \lambda_4) s_{\beta} c_{\beta} \\
		(\lambda_3 + \lambda_4) s_{\beta} c_{\beta} & 
			\lambda_2 s_{\beta}^2 + \lambda_5 c_{\beta}^2 \end{array} \right).
\end{equation}
The elements of $\mathcal{M}^2$ can be expressed in terms of the masses of the lighter and heavier mass eigenstates $h^0$ and $H^0$ and their mixing angle $\alpha$ as follows
\begin{eqnarray}
	\mathcal{M}_{11}^2 &=& m_H^2 c_{\alpha}^2 + m_h^2 s_{\alpha}^2, \nonumber \\
	\mathcal{M}_{22}^2 &=& m_H^2 s_{\alpha}^2 + m_h^2 c_{\alpha}^2, \nonumber \\
	\mathcal{M}_{12}^2 &=& s_{\alpha} c_{\alpha} (m_H^2 - m_h^2). \label{eq:alphaDefn}
\end{eqnarray}

In the event that the extra Higgs bosons of a 2HDM are discovered, we expect that their masses will be measured directly and the mixing angles (usually expressed in the form $\cos(\beta - \alpha) \equiv c_{\beta - \alpha}$ and $\tan\beta$) will be extracted from the Higgs bosons' couplings to fermions and gauge bosons (indeed, measurements of the couplings of the 125~GeV Higgs boson $h^0$ already set an absolute bound $|\cos(\beta - \alpha)| < 0.3$ for any value of $\tan\beta$ and choice of Yukawa-coupling type~\cite{CMS:2026zxu}).

We therefore attempt to re-express the parameters of the original Higgs potential in terms of these physical masses and mixing angles, along with the SM Higgs VEV.  Immediately we see that there are 7 such physical parameters in the broken phase ($v$, two mixing angles, and four masses), while there are 8 free Higgs-potential parameters in the Z2HDM.  Thus a full specification of the Z2HDM potential must include one additional parameter.  Previous analyses of the Z2HDM have chosen the additional parameter to be $m_{12}^2$ in order to highlight the role of the soft breaking of the $\zt$ symmetry, defining the so-called \emph{physical basis} (see, e.g., Ref.~\cite{Arco:2020ucn}).  In this paper we instead choose $\lambda_5$ as the additional parameter in order to highlight the hard breaking of the global $\uo$ that distinguishes the Z2HDM from the U2HDM.  We thus define an \emph{alternative physical basis}, in which the 8 free parameters of the Z2HDM are chosen as:  
\begin{equation}
    c_{\beta - \alpha}, \ t_{\beta}, \ v, \ m_h, \ m_H, \ m_A, \ m_{H^\pm}, \ \lambda_5.
\end{equation}
The U2HDM is then obtained by setting $\lambda_5 = 0$.

We can then re-express the original Lagrangian parameters in terms of the parameters of the alternative physical basis according to
\begin{eqnarray}
    \lambda_{1} &=& \frac{1}{v^2}\left(c_{\beta}^{-2} \mathcal{M}_{11}^2-t_\beta^2 m_{A}^{2}\right)-\lambda_{5}t_{\beta}^{2}
    \equiv \bar \lambda_1 - \lambda_5 t_{\beta}^2\,, \nonumber \\
    \lambda_{2} &=& \frac{1}{v^2} \left(s_{\beta}^{-2}\mathcal{M}_{22}^2-{t_{\beta}^{-2}} m_{A}^{2}\right)-\lambda_{5}t_\beta^{-2}
    \equiv \bar \lambda_2 - \lambda_5 t_{\beta}^{-2} \,,\nonumber \\
    \lambda_{3} &=& \frac{1}{v^2}\left(  \mathcal{M}_{12}^2s_{\beta}^{-1}c_{\beta}^{-1} + 2m_{H^{\pm}}^{2}-m_{A}^2\right)-\lambda_{5}
    \equiv \bar \lambda_3 - \lambda_5 \,, \nonumber\\
    \lambda_{4} &=& \frac{2}{v^{2}}\left( m^{2}_{A}-m_{H^{\pm}}^{2}\right) + \lambda_{5}
    \equiv \bar \lambda_4 + \lambda_5\,,
    \label{eq:lambardef}
\end{eqnarray}
where the elements $\mathcal{M}^2_{ij}$ are given in Eq.~(\ref{eq:alphaDefn}).  The dimensionful Lagrangian parameters $m_{11}^2$, $m_{22}^2$, and $m_{12}^2$ are obtained by inverting Eq.~(\ref{eq:m2ij}) and the first equality in Eq.~(\ref{eq:heavyMassesnotCPEven}).  We have also defined barred couplings according to
\begin{align}\label{eq:bared couplings}
	\bar \lambda_1 &= \lambda_1 + \lambda_5 t_{\beta}^2,\,
	&&\bar \lambda_2 = \lambda_2 + \lambda_5 t_{\beta}^{-2}, \nonumber \\
	\bar \lambda_3 &= \lambda_3 + \lambda_5,\,
	&&\bar \lambda_4 = \lambda_4 - \lambda_5,
    \end{align}
which reduce to the corresponding unbarred parameter in the limit $\lambda_5 = 0$.

Notice that these barred couplings are defined such that they depend only on the Higgs masses and the two angles $\alpha$ and $\beta$, so that they can be uniquely determined from (future) measurements of the Higgs mass spectrum and mixing angles.  Their physical significance is that they are exactly the four dimensionless Higgs-potential parameters in the U2HDM that would be determined from such a set of measurements.  This demonstrates that no combination of scalar masses and mixing angles is a priori sufficient to distinguish between the U2HDM and the Z2HDM.  However, theoretical constraints from perturbative unitarity and boundedness-from-below of the scalar potential (described in the next subsection) limit the viable ranges of the quartic couplings, so that mass spectra can be achieved in the Z2HDM that would be theoretically forbidden in the U2HDM.  This provides a way to distinguish the two models.  Nevertheless, a region of Z2HDM parameter space exists in which the barred couplings satisfy the theoretical constraints of the U2HDM.  In this region, the sensitivity to nonzero $\lambda_5$ that we seek can come only from measurements of a physical triple- or quartic-scalar coupling.

%%%%%%%%%%%%%%%%%%%%%%%%%%%%%%%%%%%%%%%%%%%%
\subsection{Vacuum Stability and Perturbative Unitarity}
\label{sec:unitary}

In order to ensure that the potential is bounded from below, the necessary and sufficient conditions on the quartic parameters of the Z2HDM potential are~\cite{Branco:2011iw,Klimenko:1984qx,Maniatis:2006fs}
\begin{align}
    \lambda_1 \ge 0\:,\quad 
    \lambda_2 \ge 0 \:,\quad
    \lambda_3 \ge -\sqrt{\lambda_1 \lambda_2} \:,\quad
    \lambda_3 + \lambda_4 - \left| \lambda_5 \right| \ge - \sqrt{\lambda_1 \lambda_2} \:.
    \label{eq:stability}
\end{align}
Note in particular that $\lambda_1$ and $\lambda_2$ must be positive definite.  Thus a negative value for $\bar \lambda_1$ or $\bar \lambda_2$ computed from physical Higgs masses and mixing angles would immediately exclude the U2HDM in favour of the Z2HDM.  Such negative values can arise from negative $\lambda_5$, especially if $t_{\beta}$ (or $t_{\beta}^{-1}$) is large.

The quartic parameters are also constrained by perturbative unitarity of the tree-level two-to-two scattering amplitudes.  
The eigenvalues of the matrix of zeroth partial wave amplitudes are provided in Appendix A of Ref.~\cite{Branco:2011iw} (see also Refs.~\cite{Kanemura:1993hm,Akeroyd:2000wc}) and are rewritten in terms of the barred notation defined in Eq.~\eqref{eq:bared couplings} in Appendix~\ref{app:eigenvalues}. We impose tree-level unitary by requiring each zeroth partial wave amplitude eigenvalue to satisfy $\left| \text{Re} \;a_0\right| \le 1/2$.\footnote{We use the same perturbative unitarity bound as Ref.~\cite{Branco:2011iw}, while Ref.~\cite{Bhattacharyya:2013rya} used the looser constraint $|a_0| \le 1$.} This is equivalent to imposing the requirement
\begin{equation}
    \left| a_{\pm} \right|,\;
    \left| b_{\pm} \right|,\; 
    \left| c_{\pm} \right|,\;
    \left| f_{\pm} \right|,\;
    \left| e_{1,2} \right|,\;
    \left| f_{1} \right|,\;
    \left| p_{1} \right| \le 8\pi \label{eq:unitarityBoundsOnS}\,.
\end{equation}
This allows us to determine the maximum allowed ranges of a few key parameters:
\begin{eqnarray}
    \left| a_{\pm}\right| \leq 8\pi &\implies& \left|\lambda_1 \right|, \;\left|  \lambda_2\right| \leq  \frac{8\pi}{3}\,,\nonumber \\
    \left| f_{-} \right| \leq 8\pi &\implies& \left|\bar \lambda_3\right| \leq8\pi \,,\nonumber \\
    \left| e_1 - p_1 \right| \leq \left|e_1\right| + \left|p_1\right| \le 16\pi
    &\implies& \left| \bar\lambda_4\right| \leq \frac{16\pi}{3} \,,\nonumber \\
    \left| e_1- f_{+} \right| \leq \left|e_1\right| + \left|f_{+}\right| \le 16\pi
    &\implies& \left|\lambda_5\right| \leq \frac{8\pi}{3}\,. \label{eq:unitary bounds}
\end{eqnarray}
We will use these constraints to improve the efficiency of our parameter scans in the next section.  Note that we place bounds on $\lambda_{1,2}$ rather than their barred counterparts since the latter carry a dependence on $\tan\beta$. If the scalar masses and mixing angles are such that we cannot rule out the U2HDM, then it must be the case that $\bar \lambda_1=\lambda_1 + t_\beta^2 \lambda_5$ obeys the same theoretical constraints as $\lambda_1$, i.e., $0 \leq \bar \lambda_1 \leq 8\pi/3$, and similarly for $\bar \lambda_2$. Therefore, if the masses and mixing angles are to be consistent with the U2HDM, the vacuum stability and perturbative unitary bounds on $\lambda_1$ and $\lambda_2$ impose additional constraints on $\lambda_5$ as a function of $\tan\beta$:
\begin{equation}
    \left|t_\beta^2\lambda_5\right| \le \frac{8\pi}{3} \,,\qquad  
    \left|t_\beta^{-2}\lambda_5\right| \le \frac{8\pi}{3}  \,.\label{eq:l5tanbound}
\end{equation}
The first of these becomes especially constraining at large $\tan\beta$.
We will illustrate the effect of these bounds in Sec.~\ref{sec:mixing}.

\section{Results}\label{sec:param}

We now analyze the scalar mass spectrum, mixing angles, and trilinear Higgs couplings in the U2HDM and Z2HDM, subject to theoretical and experimental constraints, and demonstrate how they can be used to distinguish between the two models. Since the experimental constraints depend on the Yukawa structure, we focus on the most popular Type-II 2HDM for our analysis; we also comment briefly on the constraints on the Type-I version.  

Our analysis makes use of three distinct sets of parameter points:
\begin{enumerate}
\item a U2HDM scan, in which $\lambda_5 = 0$;
\item a Z2HDM scan, in which $\lambda_5$ is sampled from within its full theoretically-allowed range; and
\item a restricted Z2HDM scan that we call U2HDM+$\lambda_5$, for which each point of the U2HDM scan is expanded into a collection of points by holding the physical Higgs masses and mixing angles fixed while varying $\lambda_5$, subject to the theoretical constraints. These points live within the Z2HDM, yet have masses and mixing angles consistent with the U2HDM.  In this scenario, the value of $\lambda_5$ is constrained at large $t_\beta$ by Eq.~(\ref{eq:l5tanbound}).
\end{enumerate}
These three scans will be shown in red, blue, and purple, respectively, in the plots later in this section.

\subsection{Parameter scan implementation}

To determine the viable parameter space of the models, we make use of the program \texttt{2HDMC} \cite{Eriksson:2009ws}, a calculator built for exploring the phenomenology of a general CP-conserving 2HDM. \texttt{2HDMC} applies the theoretical constraints from vacuum stability and perturbative unitarity discussed in the previous section.\footnote{By default, \texttt{2HDMC} applies the perturbative unitarity constraint $\left| a_0\right|\le 1$ (i.e. the magnitude of the two-to-two scalar $S$-matrix eigenvalues must be $\le 16 \pi$ ). Changing the constraint to that described in Sec.~\ref{sec:unitary} ($\left|\text{Re }a_0\right|\le 1 / 2$) requires changing the default limit in the \texttt{check\_unitarity} method of both the \texttt{THDM.h} and the \texttt{Constraints.h} header files from $16\pi$ to $8\pi$. \texttt{2HDMC} also allows the user to constrain the individual quartic-interaction Feynman rules for the physical Higgs bosons to be $\left|C_{\phi_1\phi_2\phi_3\phi_4}\right|\le4\pi$; we do not apply this extra constraint in our work.} It also contains an interface with the codes \texttt{HiggsBounds-5.10.2}  \cite{Bechtle:2008jh, Bechtle:2011sb, Bechtle:2012lvg, Bechtle:2013wla, Bechtle:2015pma, Bechtle:2020pkv} and \texttt{HiggsSignals-2.6.2} \cite{Bechtle:2013xfa, Stal:2013hwa, Bechtle:2014ewa, Bechtle:2020uwn} that apply the experimental constraints from non-SM Higgs searches and measurements of the $h^0$ signal rates, respectively.\footnote{\texttt{HiggsBounds-5.10.2} and \texttt{HiggsSignals-2.6.2} include experimental searches and measurements up to 2020.  More recent experimental results have been included in the successor code \texttt{HiggsTools}~\cite{Bahl:2022igd}, but this code is not yet interfaced with a two-Higgs-doublet model calculator.  Since these more recent Higgs constraints only incrementally refine the previous measurements, we expect that they will not significantly alter our conclusions.}  

\texttt{2HDMC} allows two choices of input parameters: a general parameterization consisting of the scalar potential parameters $\left\{\lambda_{1,2,\ldots, 7}, m_{12}^2,t_\beta \right\}$, and a physical parameterization consisting of $\left\{m_{h,H,A,H^\pm},m_{12}^2,s_{\beta-\alpha},t_\beta,\lambda_{6,7}\right\}$. We adopt the general parameterization because it allows for much more efficient scans.  For the U2HDM and Z2HDM scans, we set $\lambda_6 = \lambda_7 = 0$ and generate the rest of the input parameters as follows: 
\begin{itemize}
    \item $\tan\beta$ is randomly chosen from the range $t_{\beta} \in [1,10]$ for the Type-II models and $t_{\beta} \in [1,45]$ for the Type-I models.\footnote{We choose these ranges mainly for efficiency.  Values of $\tan\beta$ below 1 are strongly constrained by flavor observables as well as LHC data; see for instance Refs.~\cite{Das:2015qva,Su:2019dsf}. The parameter space of the 2HDM with large $\tan\beta$ is also strongly restricted for all Yukawa Types except Type I; see for example Refs.~\cite{ATLAS:2019nkf, CMS:2018uag,CMS:2026zxu}.}
    \item $\lambda_2$ is randomly chosen from its maximal theoretically-allowed range $\lambda_2 \in [0,8\pi/3]$.
    \item $\lambda_5$ is randomly chosen from its maximal theoretically-allowed range $\lambda_5 \in [-8\pi/3,8\pi/3]$ in the Z2HDM scan, and set to zero in the U2HDM scan.
    \item $\lambda_{3,4}$ are computed according to $\lambda_3 = \bar \lambda_3 - \lambda_5$ and $\lambda_4 = \bar \lambda_4 + \lambda_5$, using the value of $\lambda_5$ already selected and randomly choosing $\bar \lambda_{3,4}$ from their maximal theoretically-allowed ranges $\bar\lambda_3 \in [-8\pi, 8\pi]$ and $\bar \lambda_4 \in [-16\pi /3, 16\pi / 3] $.
    \item $m_{12}^2$ is computed according to $m_{12}^2 = s_{\beta} c_{\beta} (m_A^2 + v^2 \lambda_5)$, using the values of $t_{\beta}$ and $\lambda_5$ already selected and randomly choosing $m_A \in [180~{\rm GeV}, 2500~{\rm GeV}]$.
    \item $\lambda_1$ is computed according to the equation 
    \begin{equation}\lambda_1 = \frac{1}{v^2 c_{\beta}}\left( \frac{\left(\mathcal{M}_{12}^2\right)^2 + m_{h}^2\left( \mathcal{M}_{22}^2 - m_{h}^2\right)  }{\mathcal{M}_{22}^2-m_h^2}-m_{12}^2t_\beta \right) \end{equation} 
    which follows from Eq.~\ref{eq:alphaDefn},
    using $m_h = 125~{\rm GeV}$. We then check that this value of $\lambda_1$ yields $m_h<m_H$, and discard points for which the second CP-even neutral Higgs boson is lighter than 125~GeV.
\end{itemize}
We use flat linear priors within each of the specified parameter ranges.

For the U2HDM+$\lambda_5$ scan, we start with the already-generated U2HDM scan points.  For each point, we first identify $\bar \lambda_{1,2,3,4} = \lambda_{1,2,3,4}$, which holds in the U2HDM.  Then, keeping $t_{\beta}$, $m_A$, and $\bar \lambda_{1,2,3,4}$ fixed, we generate a family of points by varying $\lambda_5$ from zero to $-8\pi/3$ and from zero to $8\pi/3$ in steps chosen randomly in the range $[0,0.75]$ and then recalculating $\lambda_{1,2,3,4}$ and $m_{12}^2$.  For the Type-II model we generated additional points at small $\lambda_5$ using the same method with a smaller step size.  This procedure ensures that the physical Higgs masses and mixing angles of the resulting family of points remain identical to those of the original point in the U2HDM scan.  

For each parameter point, \texttt{2HDMC} first checks whether it is allowed by the theoretical constraints discussed above.  Surviving points are passed to \texttt{HiggsBounds}, which calculates the predicted signal rates for Higgs searches at LEP, Tevatron, and LHC, identifies the most sensitive search (based on the searches' expected limits), and determines whether the most sensitive search excludes the point at the $95\%$ confidence level.  
 
Surviving points are then passed to \texttt{HiggsSignals}, which calculates a $\chi^2$ to quantify how compatible the point's predicted signal rates for the 125~GeV Higgs boson $h^0$ at the LHC are with the measured rates. From this $\chi^2$ and a user-defined number of degrees of freedom, \texttt{HiggsSignals} computes a $p$-value.  We treat each scan point as a single model with no free model parameters, and thus set the number of degrees of freedom equal to the number of experimental observables (which is 111 in the latest version of \texttt{HiggsSignals}).  We keep only those points with $p > 0.01$, i.e., consistent with the measured couplings of $h^0$ at the 99\% confidence level.\footnote{Imposing the stronger constraint $p > 0.05$ (95\% confidence level) eliminates a very small number of scan points at low $m_A$, the effects of which are nearly invisible in the analysis that follows.}

\texttt{2HDMC} also computes the electroweak oblique parameters~\cite{Peskin:1990zt,Peskin:1991sw}.  The most constraining oblique parameter in 2HDMs is $T$, which is sensitive to the mass differences of the Higgs bosons and typically restricts e.g.\ $|m_H-m_{H^\pm}|\lesssim \mathcal{O}(100~{\rm GeV})$~\cite{Arco:2020ucn}.  This constrains the 2HDM parameter space when the heavy Higgs bosons are below the TeV scale.  Since the constraints from the oblique parameters are sensitive to additional new physics beyond the 2HDM, we do not apply them in our scans, but instead show contours of $m_i -m_j = \pm 100~{\rm GeV}$ in the plots in the next subsection in order to provide an estimate of their effects.

%%%%%%%%%%%%%%%%%%%%%%%%%%%%%%%%%%%%%%%%%%%
\subsection{Mass spectra in the U2HDM and Z2HDM}
\label{sec:massConstraints}

\begin{figure}[!t]
    \centering
    \includegraphics[width=0.48\linewidth]{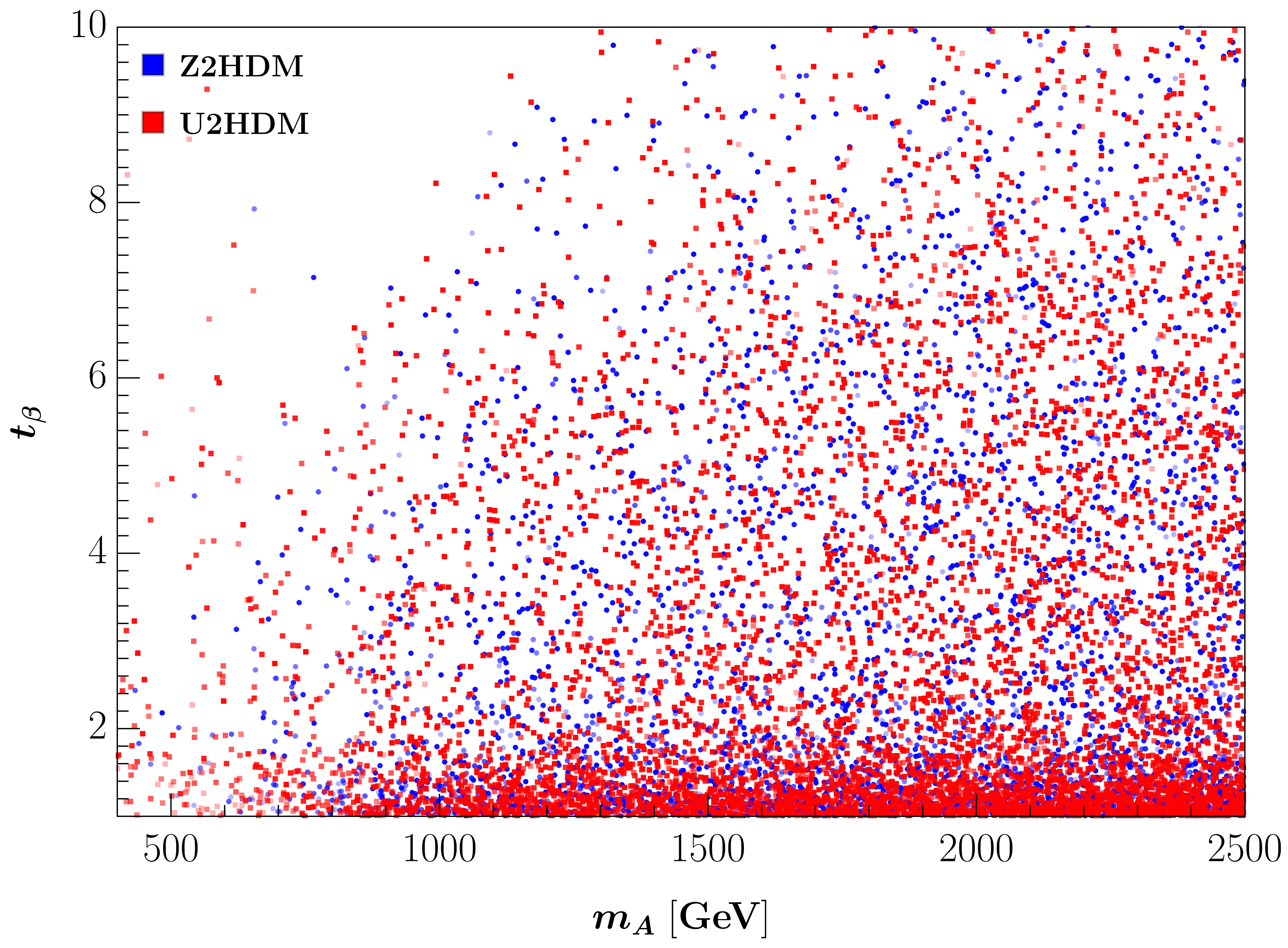}
    \caption{Comparison of parameter points allowed in the U2HDM (red) and Z2HDM (blue) Type-II 2HDMs in the $m_A$--$\tb$ plane.}
    \label{fig:tbma}
\end{figure}

We now proceed to examine the physical mass spectrum of the additional Higgs bosons in the Z2HDM and U2HDM and describe how it can be used to distinguish the two models.  Numerical results in this section show only the points that survive all theoretical and experimental constraints within the Type-II version of the two models, in which the experimental constraints are generally more stringent.  We checked that the results in the Type-I version are very similar.  The Z2HDM and U2HDM populate the same region in the $m_A$--$\tb$ plane, as shown in Fig.~\ref{fig:tbma}.  Sensitivity to nonzero $\lambda_5$ in the mass spectrum instead appears most directly in the allowed mass differences between pairs of heavy Higgs bosons.

The most sensitive observable is the mass difference $m_H - m_A$ between the neutral CP-even and CP-odd heavy Higgs bosons.  We can obtain an analytic expression for this observable by combining the first expressions in Eqs.~(\ref{eq:bared couplings}) and~(\ref{eq:alphaDefn}) in the Z2HDM to obtain
\begin{align}
    m_H^2 c_\alpha^2 + m_h^2s_{\alpha}^2 &= m_A^2 s_\beta^2 +v^2 \left(c_\beta^2 \lambda_1 + s_\beta^2 \lambda_5 \right) .
\end{align}
This can be rewritten in terms of $\tb$ and $(\beta-\alpha)$ as
\begin{align}
    t_\beta^2 \left( m_H^2 s_{\beta-\alpha}^2 - m_A^2\right)  &= v^2 \left( \lambda_1 + \tb^2 \lambda_5 \right) - 2t_\beta c_{\beta-\alpha}s_{\beta-\alpha} \left(m_H^2 - m_h^2 \right)\nonumber\\ 
    &- c_{\beta-\alpha}^2 \left( m_H^2 + t_\beta^2 m_h^2\right)-s_{\beta-\alpha}^2 m_h^2\,.
\end{align}
We now note that the experimental measurements of the $h^0$ couplings restrict the models to parts of parameter space close to the \emph{alignment limit}~\cite{Craig:2013hca,Carena:2013ooa}, in which the $h^0$ couplings approach their SM values; i.e., the \texttt{HiggsSignals} constraints tend to restrict $|\cba| \ll 1$.
Working in this limit and keeping terms up to linear order in $c_{\beta-\alpha}$, we get,
\begin{eqnarray}\label{eq:massSplitting}
    m_H^2-m_A^2 &=& v^2\left( \frac{\lambda_1}{t_\beta^2}+\lambda_5 \right) - \frac{2 c_{\beta-\alpha}}{\tb} \left( m_H^2 - m_h^2 \right) - \frac{m_h^2}{\tb^2} \,.
\end{eqnarray}
Taking $c_{\beta-\alpha} \rightarrow 0$ then yields 
\begin{equation}\label{eq:mhma}
    m_H^2-m_A^2 \to v^2 \left(\frac{\lambda_1}{t_\beta^2}+\lambda_5  -\frac{m_h^2}{t_\beta^2 v^2} \right) \simeq v^2 \left(\frac{(\lambda_1 - 0.26)}{t_\beta^2}+\lambda_5 \right),
\end{equation}
where we used $m_h \simeq 125$~GeV and $v \simeq 246$~GeV.   

\begin{figure}[!t]
    \centering
    \includegraphics[width=0.48\linewidth]{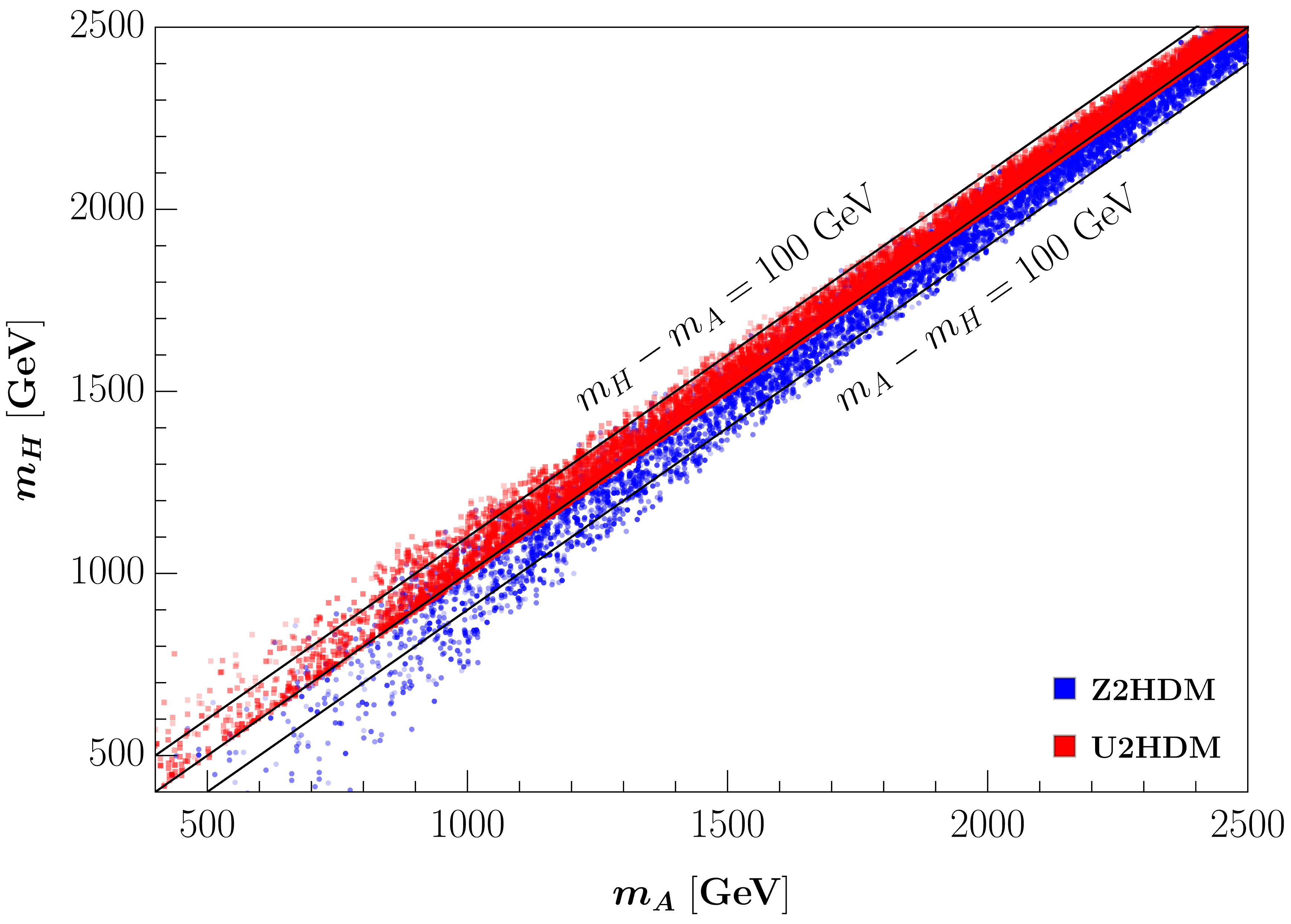}
    \includegraphics[width=0.48\linewidth]{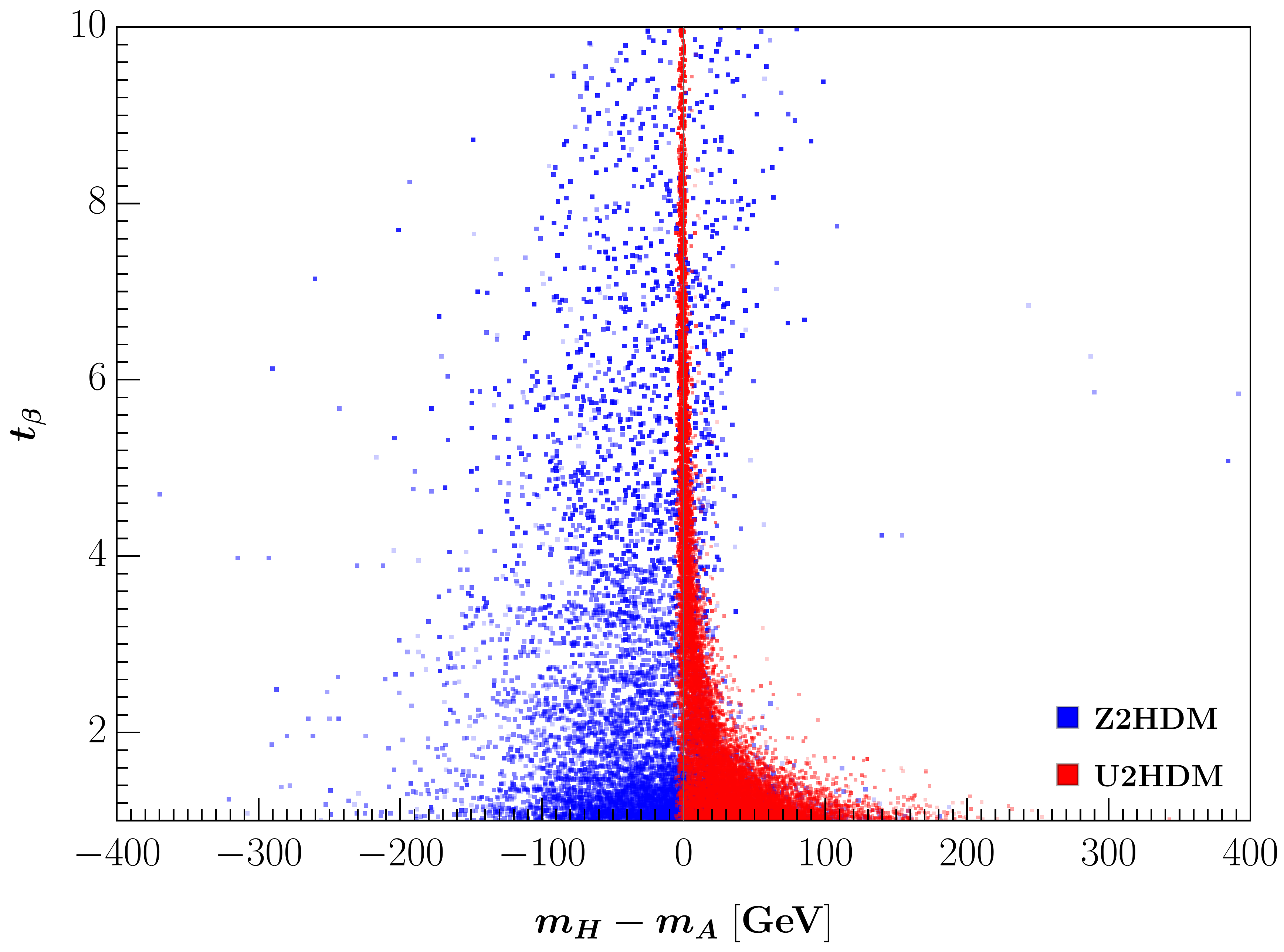}
    \caption{ Results of the numerical scan for U2HDM (red) and Z2HDM (blue) in the Type-II 2HDM.  Note that the red points are plotted on top of the blue points; any valid scan point in the U2HDM is by definition also valid in the Z2HDM. \textit{Left:} Mass spectrum $m_H$ vs. $m_A$, the dashed line corresponds to $m_H = m_A$; \textit{Right:} Mass hierarchy between $m_H$ and $m_A$ and its dependence on $t_\beta$.}
    \label{fig:mhma}
\end{figure}

In the Z2HDM, this splitting can take either sign and be quite sizable, even at large $\tb$, for which $|m_H^2 - m_A^2| \lesssim (712~{\rm GeV})^2$, where we used the bound $|\lambda_5| \leq 8\pi/3$ from perturbative unitarity.  In the U2HDM, however, $\lambda_5=0$, leading to two important restrictions on this mass splitting.  First, it obtains a strict \emph{lower} bound due to the boundedness-from-below condition $\lambda_1 \geq 0$, i.e., $m_H^2 - m_A^2 \geq -m_h^2/\tb^2$ in the alignment limit.  This eliminates almost all of the parameter space in which $m_H < m_A$.  This can be seen in the left panel of Fig.~\ref{fig:mhma}, where we plot the Z2HDM (blue) and U2HDM (red) scan points that pass all theoretical and experimental constraints in the $m_A$--$m_H$ plane. We see that $m_H > m_A$ for almost all points in the U2HDM scan; however, a few points have $m_H < m_A$, corresponding to $\lambda_1 \lesssim 0.26$.

Second, at large $\tb$ in the U2HDM, all contributions to $m_H^2 - m_A^2$ that survive in the alignment limit are suppressed by $\tb^2$.  This means that at moderate to large $\tb$, these two masses become almost degenerate, in dramatic contrast to the Z2HDM.  This effect was observed numerically in Ref.~\cite{Bhattacharyya:2013rya}.  We show this in the right panel of Fig.~\ref{fig:mhma}, where we plot $m_H - m_A$ versus $\tb$.  At large $\tb$ we can therefore use a measurement of $m_H-m_A$ to either exclude the U2HDM, or to set a stringent upper bound on $|\lambda_5|$ within the Z2HDM.  The smaller the upper bound on $|\lambda_5|$, the stronger the theoretical attractiveness of the more restrictive symmetry of the U2HDM.

We now discuss the other two mass splittings.  From Eq.~({\ref{eq:lambardef}), the mass splitting between $m_{H^{\pm}}$ and $m_A$ is given by
\begin{equation}\label{eq:mhpma}
    m_{H^\pm}^2 - m_A^2 
    = -\frac{v^2}{2} \left( \lambda_4 - \lambda_5 \right)
    = -\frac{v^2}{2} \bar{\lambda}_4\,,
\end{equation}
where from perturbative unitarity we have $|\bar{\lambda}_4| \leq 16\pi/3$. In the U2HDM case, $\lambda_5 = 0$ and the mass splitting is proportional to $\lambda_4$. Numerical results are given in the left panel of Fig.~\ref{fig:mhpmh}. We see that the U2HDM tends to favour higher $m_{H^{\pm}}$ values for a given $m_A$; this restriction is due to the interplay of the theoretical constraints in the multidimensional parameter space of the quartic couplings. This mass splitting therefore provides some distinguishing power, and could be used to exclude the U2HDM in favour of the Z2HDM; however, it does not provide a strong constraint on $\lambda_5$.

\begin{figure}[!t]
    \centering
    \includegraphics[width=0.48\linewidth]{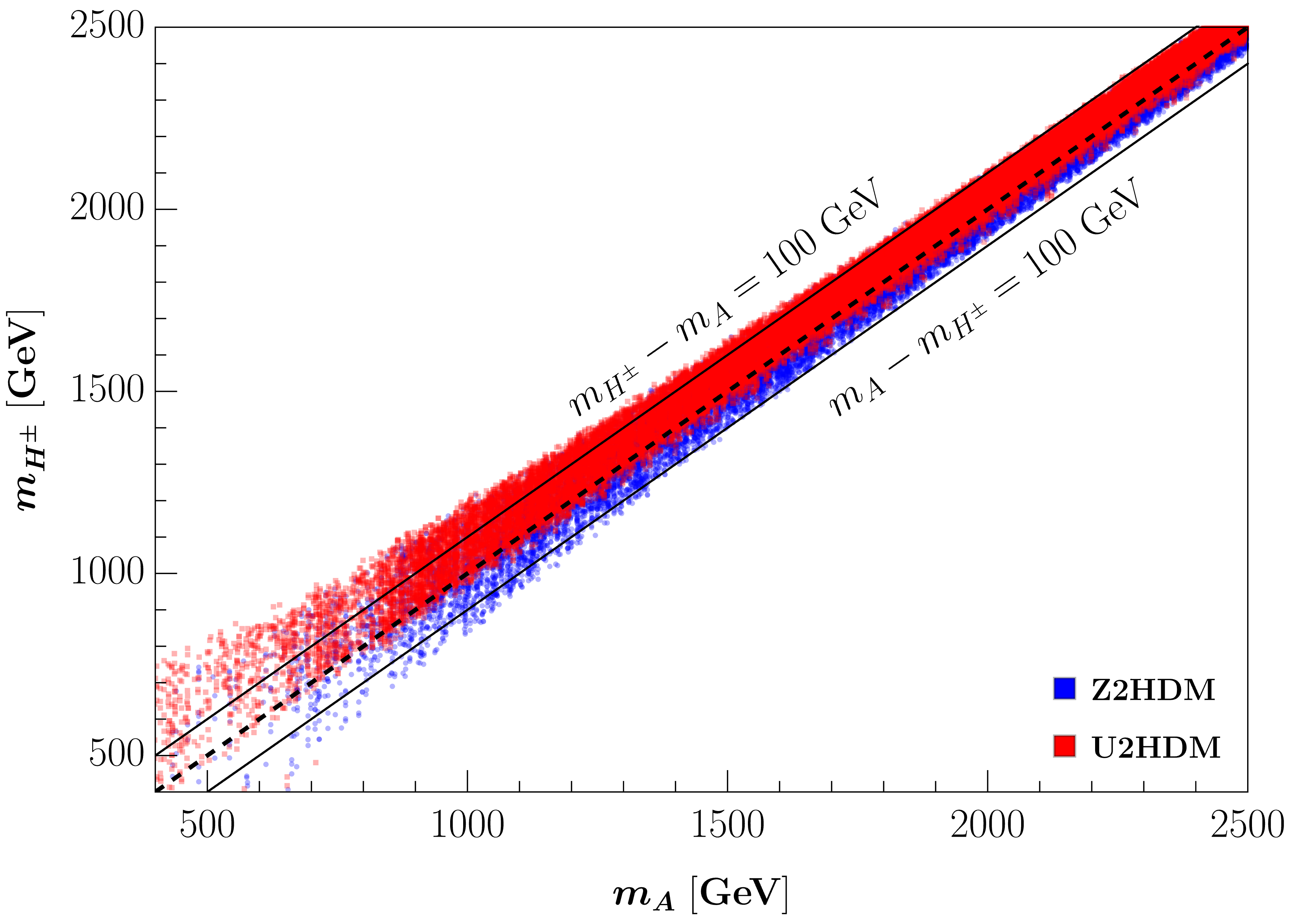}
    \includegraphics[width=0.48\linewidth]{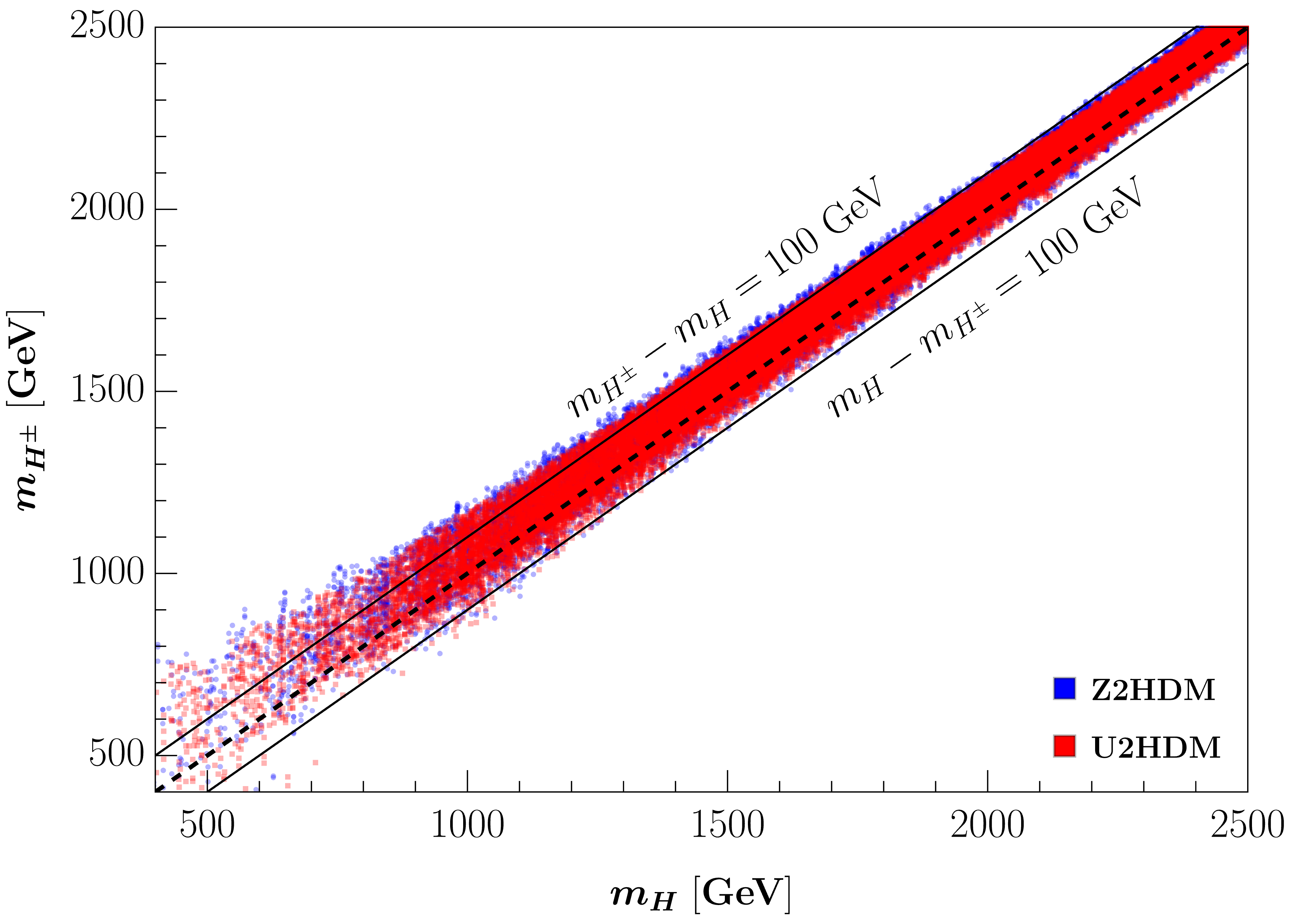}
    \caption{Same as the left panel of Fig.~\ref{fig:mhma} but for $m_{H^\pm}$ vs.\ $m_A$ (\textit{left}) and $m_{H^\pm}$ vs.\ $m_H$ (\textit{right}).}
    \label{fig:mhpmh}
\end{figure}

We obtain an expression for the mass splitting between $m_{H^{\pm}}$ and $m_H$ by combining Eqs.~(\ref{eq:mhma}) and~(\ref{eq:mhpma}), again working in the alignment limit:
\begin{align}
    m_{H^{\pm}}^2-m_H^2 = -\frac{v^2}{2}\,\left(\lambda_4 + \lambda_5 +\frac{2(\lambda_1 - 0.26)}{t_\beta^2}\right)\,.
\end{align}
As the above expression involves two quartic couplings in addition to $\lambda_5$, the sensitivity to $\lambda_5$ is lost and the allowed range of mass splittings is essentially the same in the U2HDM and Z2HDM, as shown in the right panel of Fig.~\ref{fig:mhpmh}.

We finally note that the internal correlations among the three heavy Higgs masses, $\tb$, and $\cba$ can be maximally exploited by using them to directly compute $\bar \lambda_{1,2,3,4}$ and then checking whether these barred couplings obey the boundedness-from-below and perturbative unitarity constraints with $\lambda_5 = 0$.  This provides the most stringent possible test of the theoretical consistency of the U2HDM based only on mass spectrum and mixing angle measurements.

%%%%%%%%%%%%%%%%%%%%%%%%%%%%%%%%%%%%%%%%
\subsection{U2HDM+$\lambda_5$ scan and trilinear Higgs couplings}

We now consider the scenario in which the mass spectrum and mixing angles are fully consistent with the U2HDM, but $\lambda_5$ can still be nonzero, placing us in the Z2HDM.  This scenario is captured by the U2HDM+$\lambda_5$ scan.  In this section we characterize the parameter space allowed in this scenario and demonstrate how trilinear Higgs couplings provide direct access to the value of $\lambda_5$.  We finally comment on the importance of a precision measurement of $\cba$ in the interpretation of the Higgs trilinear couplings.

%%%%%%%%%%%%%%%%%%%%%%%%%%%%%%%%%%%%%%%%%%%%
\subsubsection{Characterizing the U2HDM+$\lambda_5$ scenario}\label{sec:mixing}

We begin by examining the range of $\lambda_5$ populated in the U2HDM+$\lambda_5$ scan.
In Fig.~\ref{fig:mAl5} we plot the allowed values of $\lambda_5$ as a function of $m_A$ in the U2HDM+$\lambda_5$ scan, for both Type-II and Type-I Yukawa couplings (the Yukawa coupling type affects only the experimental constraints).  Since our analysis of trilinear couplings will focus on the Type-II model, we generated a larger number of scan points for this model, leading to the difference in density of points in the two panels of Fig.~\ref{fig:mAl5}.  We find that $-6 \lesssim \lambda_5 \lesssim 0.5$ is populated in the scan, with the range somewhat more restricted at lower $m_A \lesssim 750$~GeV.  This low-$m_A$ restriction is less severe in the Type-I version of the model due to its weaker experimental constraints.

\begin{figure}[!t]
    \centering
    \includegraphics[width=0.48\linewidth]{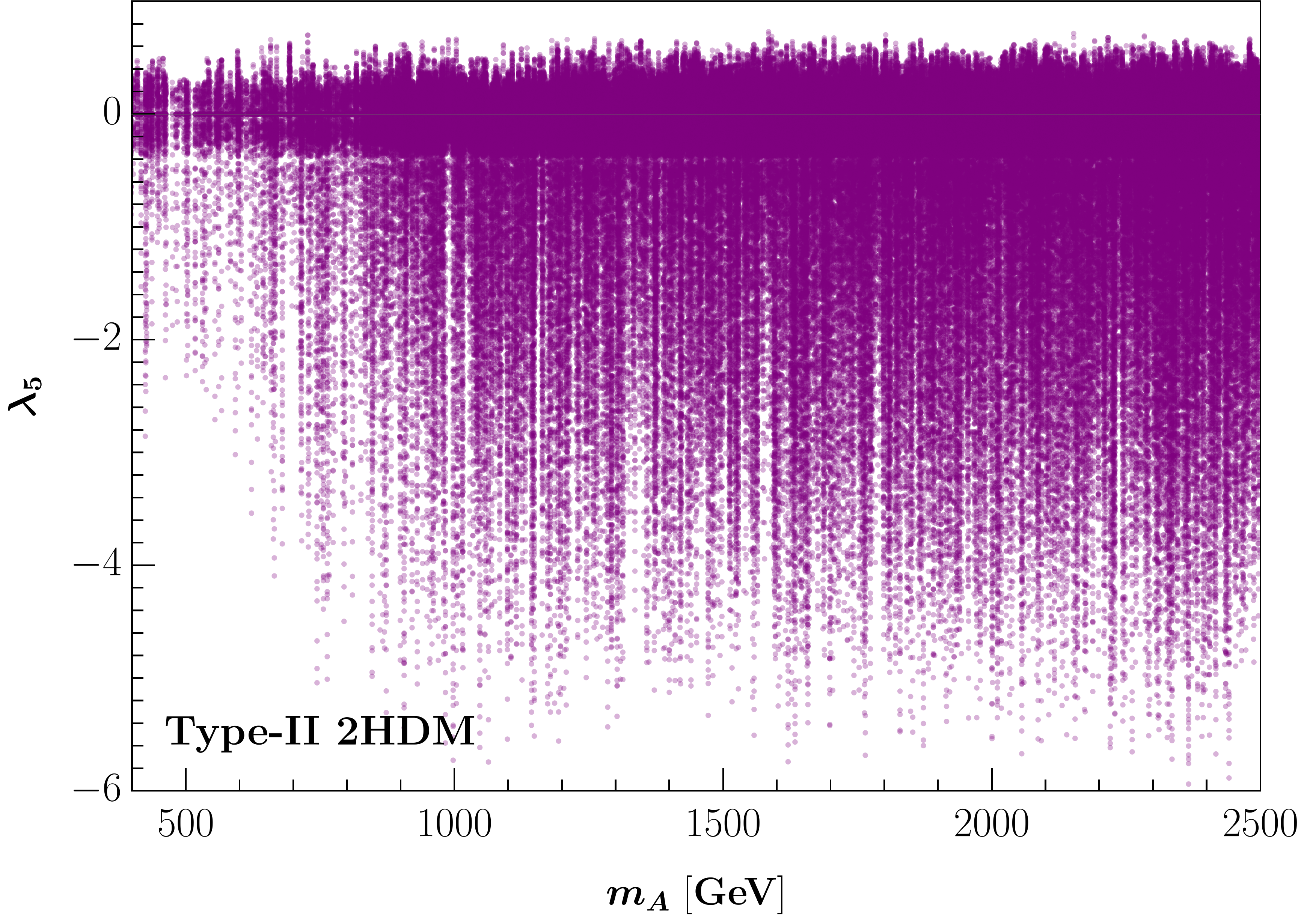}
    \includegraphics[width=0.48\linewidth]{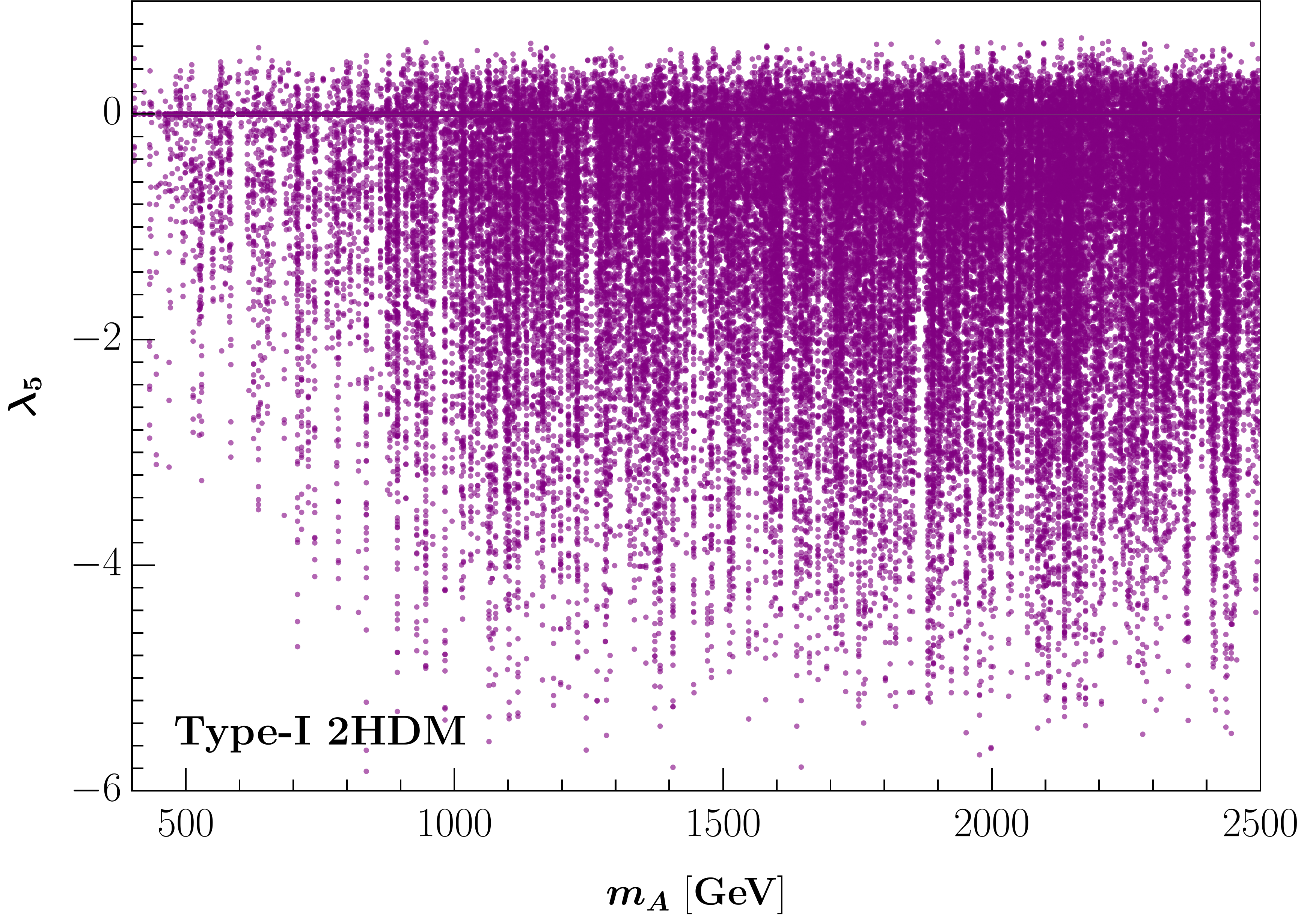}
    \caption{Allowed values of $\lambda_5$ as a function of $m_A$ in the U2HDM+$\lambda_5$ scenario with Type-II (\emph{left}) and Type-I (\emph{right}) Yukawa couplings. See text for details.}
    \label{fig:mAl5}
\end{figure}

In Fig.~\ref{fig:scanU1Z2tanb} we plot the allowed values of $\lambda_5$ as a function of $\tb$ in the U2HDM+$\lambda_5$ scan, for both Type-II and Type-I Yukawa couplings. We find that the allowed range of $\lambda_5$ in this scan is restricted at large $\tan\beta$, in accordance with the theoretical constraint $|\tb^2 \lambda_5| \leq 8\pi/3$, which is shown by the grey curves.  Again we see a sharp cutoff of positive $\lambda_5$ values, with the maximum allowed value decreasing with decreasing $\tb$.  This preference for negative $\lambda_5$ arises from the boundedness-from-below constraints of Eq.~(\ref{eq:stability}); in particular, for a point to appear in the U2HDM+$\lambda_5$ scan, these constraints must be satisfied for the barred couplings (so that the point is allowed in the U2HDM) as well as the unbarred couplings (so that the point is allowed in the Z2HDM).  This imposes the constraint $\bar \lambda_3 - \lambda_5 \geq - \sqrt{(\bar \lambda_1 - \lambda_5 \tb^2) (\bar \lambda_2 - \lambda_5 \tb^{-2})}$, while the two terms in parentheses under the square root must be positive definite.  Holding the barred couplings fixed while increasing $\lambda_5$ drives the right-hand side toward zero while the left-hand side decreases, leading quickly to a violation of the constraint.  Negative $\lambda_5$ presents no such difficulty.

\begin{figure}
    \centering
    \includegraphics[width=0.48\linewidth]{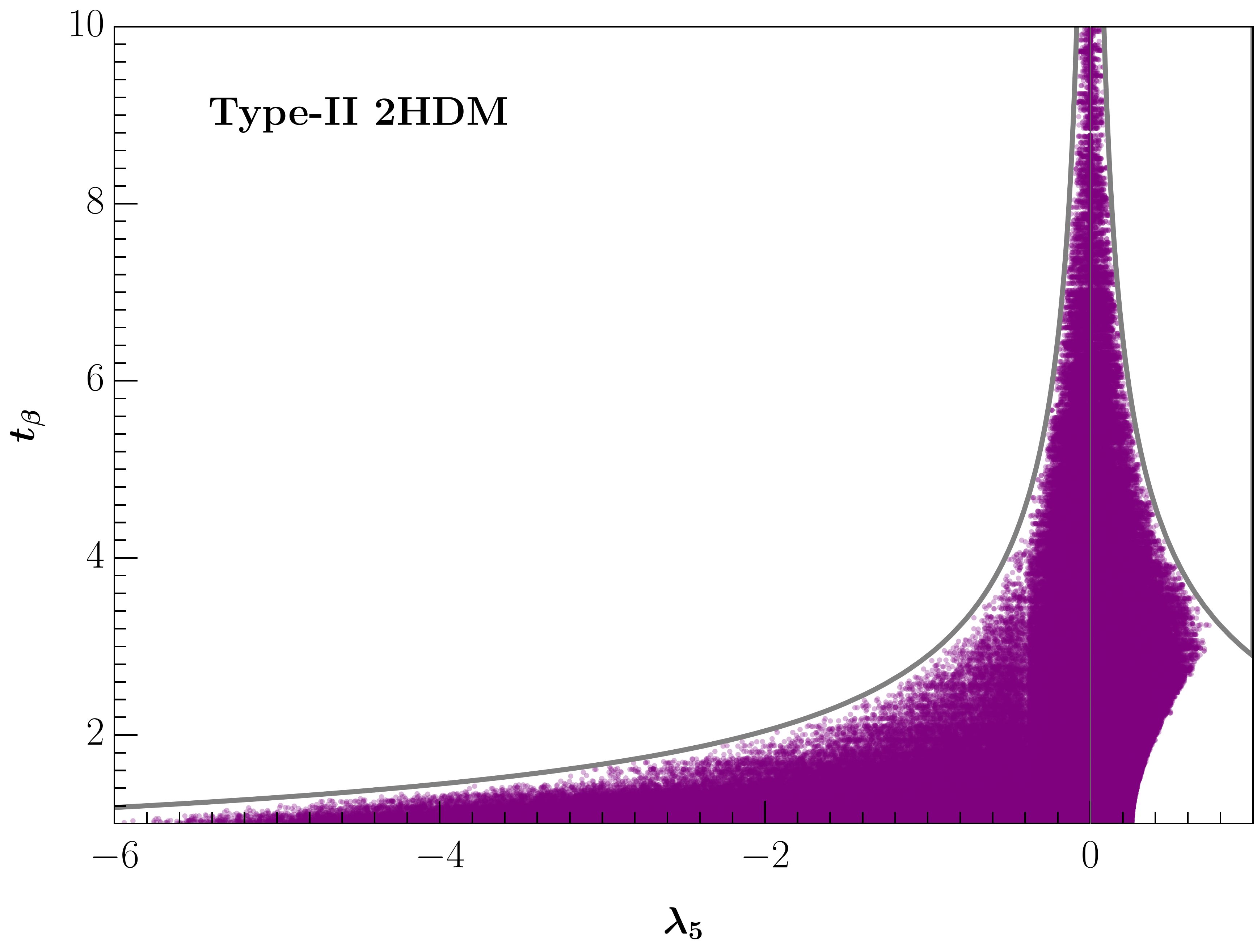}
    \includegraphics[width=0.48\linewidth]{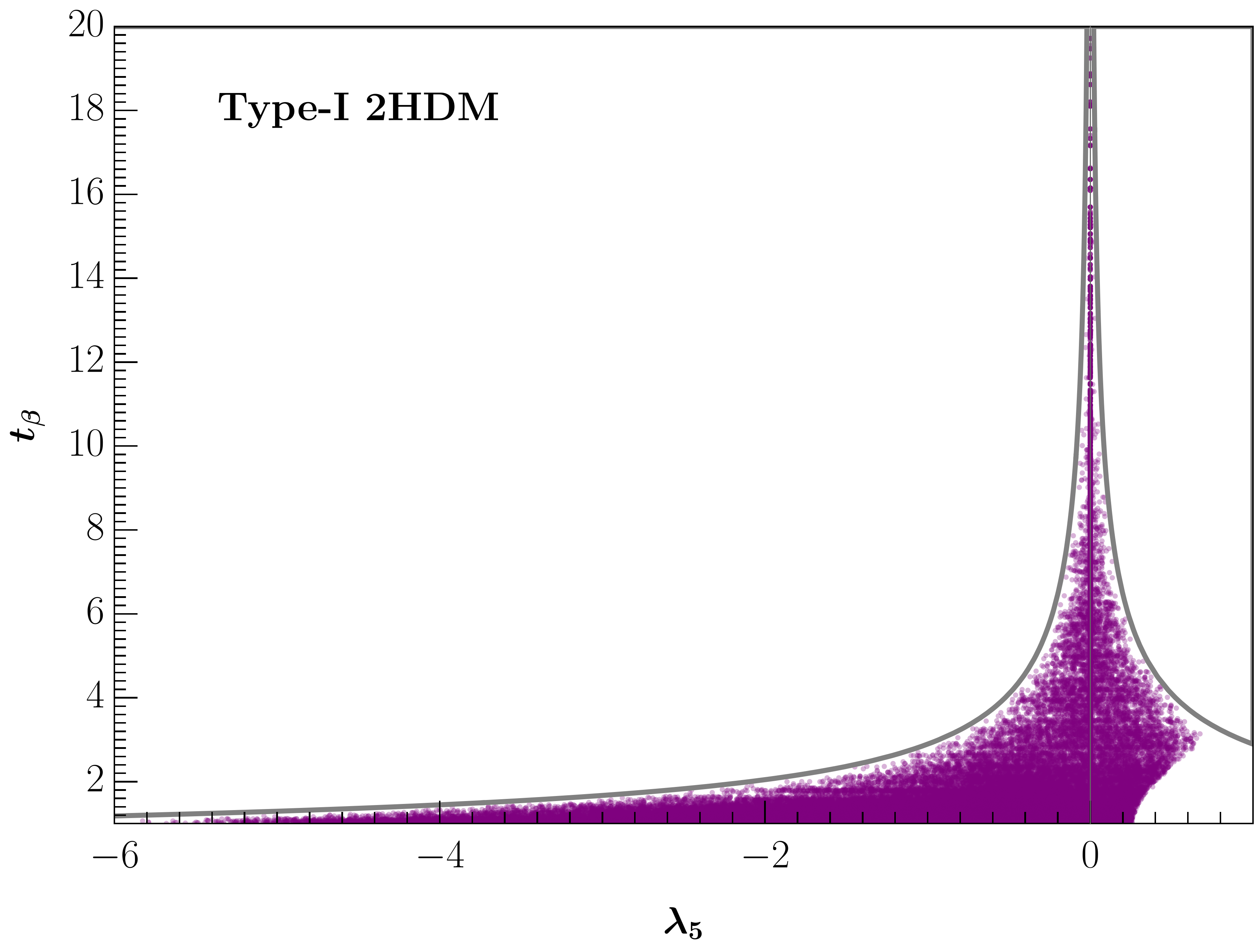}
    \caption{Allowed values of $\lambda_5$ as a function of $\tan \beta$ in the U2HDM+$\lambda_5$ scenario, with Type-II ({\it left}) and Type-I ({\it right}) Yukawa couplings. The grey curves represent the bound $|\tb^2 \lambda_5| \leq 8\pi/3$ [Eq.~(\ref{eq:l5tanbound})], which arises from the theoretical constraints.}
    \label{fig:scanU1Z2tanb}
\end{figure}

\begin{table}[!t]
    \centering
    \begin{tabular}{cccc}\hline \hline
        Model & $\kappa_{V}$ & $\kappa_{u}$  & $\kappa_{d} = \kappa_{l}$ \\ \hline
        Type I & $s_{\beta-\alpha}$ & $\frac{c_\alpha}{s_\beta} = (s_{\beta-\alpha} + t_{\beta}^{-1}c_{\beta-\alpha} )$ & $\frac{c_\alpha}{s_\beta} = (s_{\beta-\alpha} + t_{\beta}^{-1}c_{\beta-\alpha} )$ \\
        Type II & $s_{\beta-\alpha}$ & $\frac{c_\alpha}{s_\beta} = (s_{\beta-\alpha} + t_{\beta}^{-1}c_{\beta-\alpha} )$ & $-\frac{s_\alpha}{c_\beta} = (s_{\beta-\alpha} - t_{\beta}c_{\beta-\alpha} )$ \\ \hline \hline
    \end{tabular}
    \caption{Couplings of $h^0$ to vector bosons ($V = W^{\pm},Z$) and fermions ($u$, $d$, $l$) normalized to their SM values, in the Type-I and Type-II 2HDMs.}
    \label{tab:light scalar-fermion coupling}
\end{table}

We now turn to the mixing angle $\cba$, which controls the deviations of the $h^0$ couplings from those of the SM Higgs.  As $m_A$ becomes large, $\cba \sim \mathcal{O}(v^2/m_A^2)$ is naturally suppressed by the \emph{decoupling limit}~\cite{Gunion:2002zf}.  At moderate $m_A$, $\cba$ is constrained by the measurements of $h^0$ couplings to be small, so that scan points that survive the \texttt{HiggsBounds} constraints lie close to the alignment limit~\cite{Craig:2013hca,Carena:2013ooa}.  We illustrate this by plotting $|\cba|$ versus $\tb$ for the allowed U2HDM+$\lambda_5$ scan points in Fig.~\ref{fig:scanU1Z2cba}, for both Type-II and Type-I Yukawa couplings.  Most of the points are restricted to $|\cba| \lesssim 0.1$, corresponding to $\sba \gtrsim 0.995$.

In both cases, however, there are a few points for which $0.2 \lesssim |\cba| \lesssim 0.45$, which appear for $\tb \gtrsim 4$.  To understand these regions, we consider the couplings of $h^0$ to vector boson and fermion pairs, given in Table~\ref{tab:light scalar-fermion coupling}.  In the Type-I model these points are due to the decreased sensitivity of the $h^0$ couplings to fermions to $\cba$ at large $\tb$.  In the Type-II model they are due to the so-called ``wrong-sign Yukawa region''~\cite{Biswas:2015zgk, Ferreira:2014naa}, in which $\kappa_{V, u} \approx 1$ while $\kappa_{d,l} \approx -1$.  This wrong-sign Yukawa region is disfavoured but not yet excluded by LHC Higgs coupling measurements.  Both of these effects are clearly visible in the 2HDM Higgs coupling fits of ATLAS (Fig.~18 of Ref.~\cite{ATLAS:2019nkf}) and CMS (Fig.~19 of Ref.~\cite{CMS:2018uag}).

\begin{figure}
    \centering
    \includegraphics[width=0.48\linewidth]{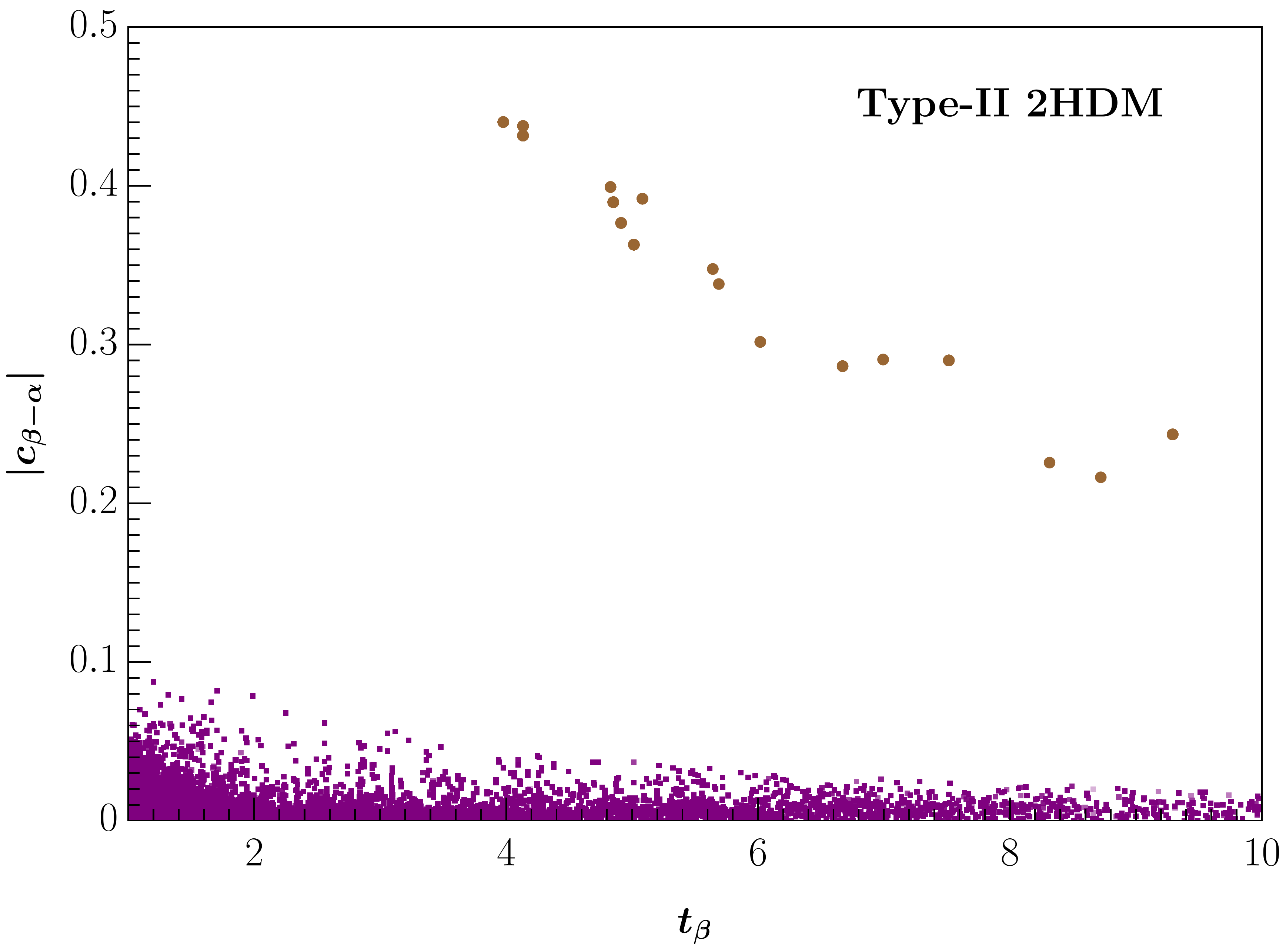}
    \includegraphics[width=0.48\linewidth]{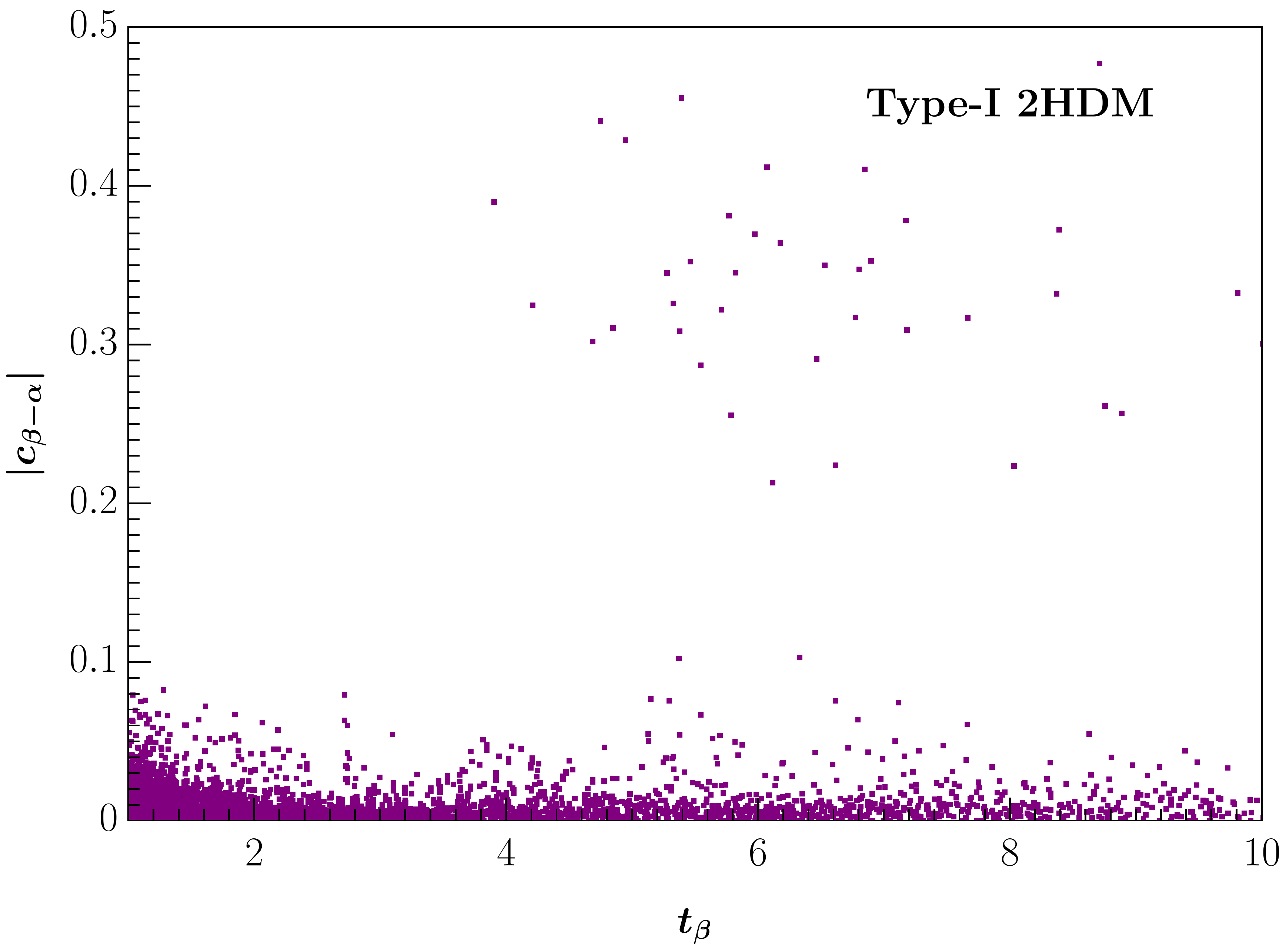}
    \caption{
    Allowed values of $\tb$ versus $|\cos(\beta-\alpha)|$ in the U2HDM+$\lambda_5$ scenario, for Type-II ({\it left}) and Type-I ({\it right}) Yukawa couplings. The points in the wrong-sign Yukawa coupling region in the Type-II model are shown in brown (see text for details).}
    \label{fig:scanU1Z2cba}
\end{figure}

We finally plot the allowed values of $\lambda_5$ as a function of $|\cba|$ in the U2HDM+$\lambda_5$ scan in Fig.~\ref{fig:scanU1Z2sba}, for both the Type-II and Type-I models.  We see that the widest range of $\lambda_5$ is allowed when $\cba \to 0$.  As $|\cba|$ increases below 0.1 the range of $\lambda_5$ becomes mildly restricted; this is mainly due to the largest $|\cba|$ values in this range corresponding to lower $m_A$ values.  The small number of points with $|\cba| \gtrsim 0.1$ only allow $|\lambda_5| \lesssim 0.5$ in either model, because they correspond to values of $\tb \gtrsim 4$, for which $\lambda_5$ is restricted by the $|\tb^2 \lambda_5| \leq 8\pi/3$ constraint in the U2HDM+$\lambda_5$ scan.

\begin{figure}[!t]
    \centering
    \includegraphics[width=0.48\linewidth]{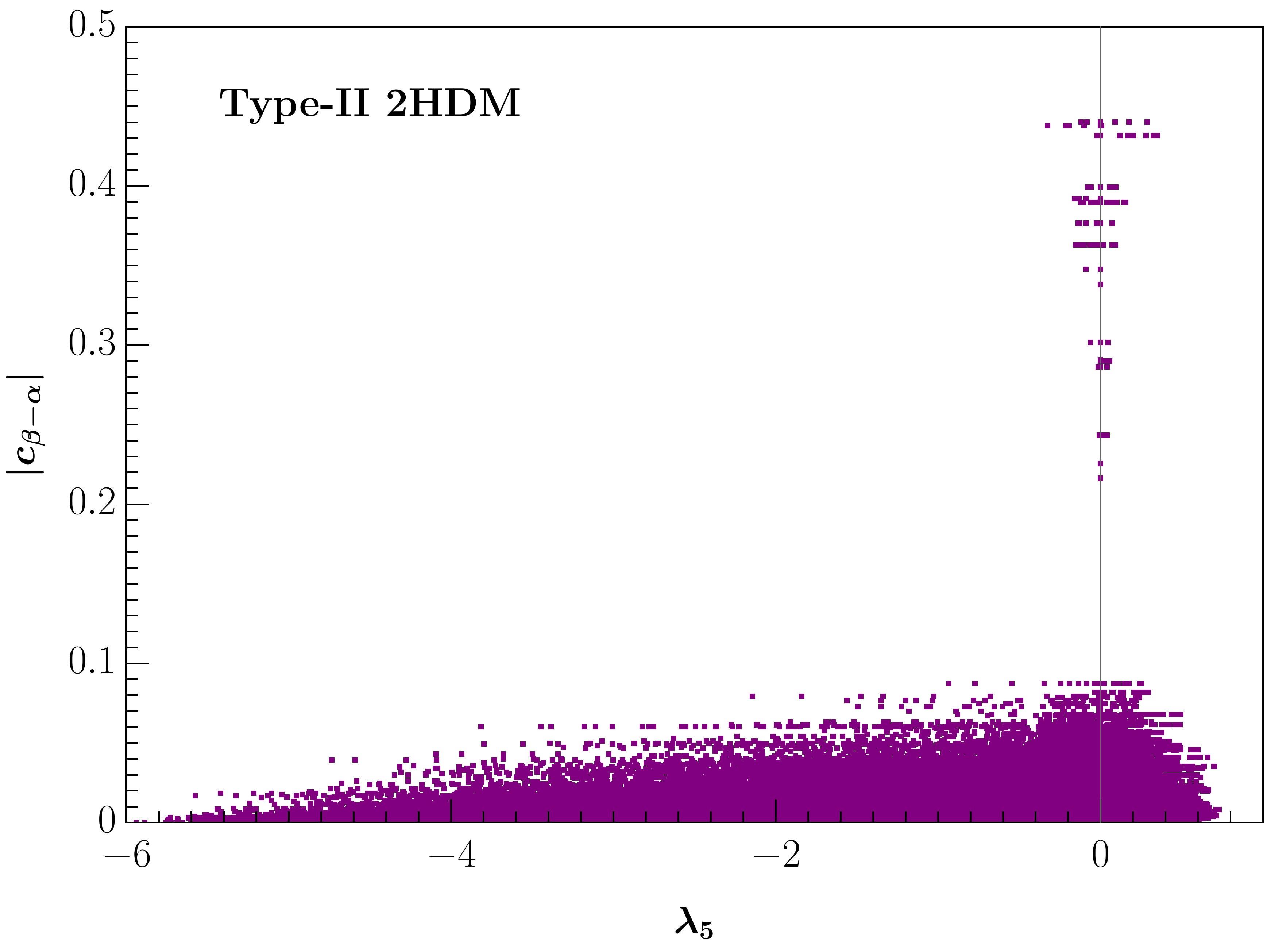}
    \includegraphics[width=0.48\linewidth]{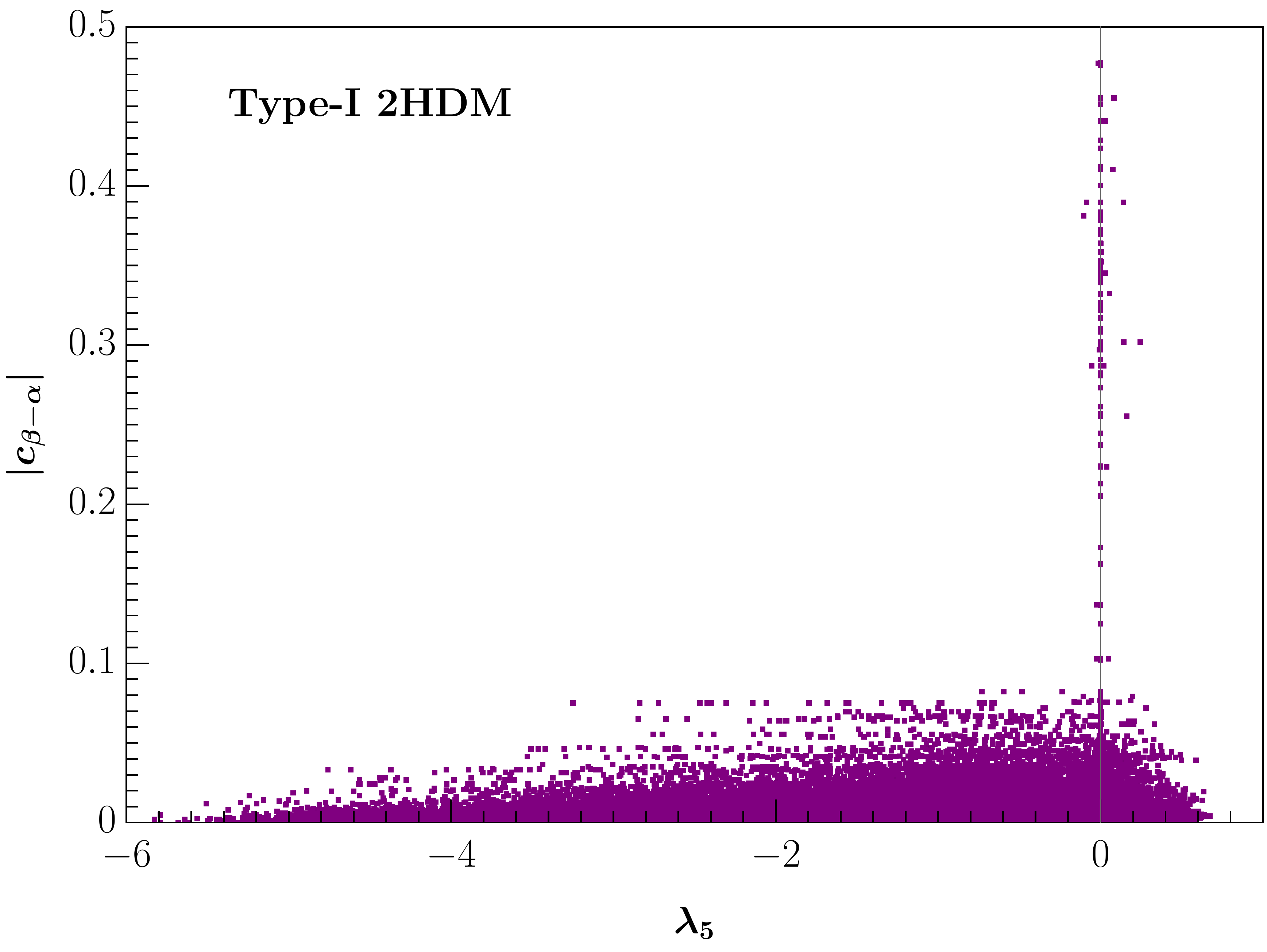}
    \caption{
    Allowed values of $\lambda_5$ as a function of $|\cos(\beta-\alpha)|$ in the U2DHM+$\lambda_5$ scenario, for Type-II ({\it left}) and Type-I ({\it right}) Yukawa couplings.
    }
    \label{fig:scanU1Z2sba}
\end{figure}

%%%%%%%%%%%%%%%%%%%%%%%%%%%%%%%%%%%%%%%%%%%%
\subsubsection{Trilinear Higgs couplings}

We now examine the trilinear Higgs couplings and show that they can be used to extract the value of $\lambda_5$ in the U2HDM+$\lambda_5$ scenario.  After EWSB, the scalar potential of the Z2HDM contains the following trilinear Higgs interactions, expressed in the alternative physical basis:\footnote{Note that the $A^0 H^+ H^-$ coupling is zero due to parity conservation.}
\begin{eqnarray}\label{eq:trilinear}
	V &\supset& H^0 H^+ H^- v \left[ \frac{1}{v^2}\left[c_{\beta-\alpha}\left( m_H^2 + 2m_{H^\pm}^2 - 2m_A^2\right) + s_{\beta-\alpha}\left(t_\beta - t_\beta^{-1} \right)\left( m_H^2 - m_A^2\right)\right]  \right.  \nonumber \\
        && \qquad \qquad \qquad \left. - \lambda_5 \left( s_{\beta - \alpha} (t_{\beta}-t_{\beta}^{-1}) + 2 c_{\beta - \alpha} \right) \right]  \nonumber \\
    && + h^0 H^+ H^- v \left[ \frac{1}{v^2}\left[ s_{\beta-\alpha}\left(m_h^2 +2m_{H^\pm}^2-2m_A^2 \right) - c_{\beta-\alpha} \left( t_\beta - t_\beta^{-1} \right)\left(m_h^2-m_A^2 \right) \right]  \right. \nonumber \\
        && \qquad \qquad \qquad \left. - \lambda_5 \left( 2 s_{\beta - \alpha} - c_{\beta - \alpha} (t_{\beta}-t_{\beta}^{-1}) \right) \right]  \nonumber \\
    &&+H^0 H^0 H^0 v \left[ \frac{3}{6v^2}\left[  c_{\beta-\alpha} m_H^2 + 2 c_{\beta-\alpha}s_{\beta-\alpha}^2 \left( m_H^2 - m_A^2 \right) + s_{\beta-\alpha}^3 \left( t_\beta- t_\beta^{-1}  \right)\left(m_H^2 -m_A^2 \right)  \right] \right. \nonumber \\
        && \qquad \qquad \qquad \left. -\frac{3}{6} \lambda_5 s_{\beta-\alpha}^2 \left(2c_{\beta-\alpha}  + s_{\beta-\alpha}\left(t_\beta - t_\beta^{-1} \right) \right)\right] \nonumber \\
	&& + h^0 H^0 H^0 v \left[ \frac{s_{\beta-\alpha}}{2v^2}\left[\left(m_h^2 + 2m_H^2 -3m_A^2\right)\left( 2s_{\beta-\alpha}^2 - 1 - s_{\beta-\alpha}c_{\beta-\alpha}\left(t_\beta - t_\beta^{-1} \right) \right) +m_A^2 \right]\right.  \nonumber \\
        && \qquad \qquad \qquad \left. -\frac{1}{2} \lambda_5 s_{\beta - \alpha} \left(2 s_{\beta-\alpha}^2 - 3 s_{\beta - \alpha} c_{\beta - \alpha} (t_{\beta} - t_{\beta}^{-1}) - 4 c_{\beta - \alpha}^2 \right) \right]  \nonumber \\
    && + h^0 h^0 H^0 v \left[ \frac{c_{\beta-\alpha}}{2v^2}\left[ \left(m_H^2+2m_h^2-3m_A^2\right)\left( 1 - 2s_{\beta-\alpha}^2 +     s_{\beta-\alpha}c_{\beta-\alpha} \left(t_\beta - t_\beta^{-1} \right) \right) +m_A^2 \right] \right. \nonumber \\
        && \qquad \qquad \qquad \left. -\frac{1}{2} \lambda_5 c_{\beta - \alpha} \left( -4 s_{\beta - \alpha}^2 + 3 s_{\beta - \alpha} c_{\beta - \alpha} (t_{\beta} - t_{\beta}^{-1}) + 2 c_{\beta - \alpha}^2 \right) \right]  \nonumber \\
    && + h^0 h^0 h^0 v \left[ \frac{3}{6v^2}\left[  s_{\beta-\alpha} m_h^2 + 2 s_{\beta-\alpha}c_{\beta-\alpha}^2 \left( m_h^2 - m_A^2 \right) - c_{\beta-\alpha}^3 \left( t_\beta- t_\beta^{-1}  \right)\left(m_h^2 -m_A^2 \right)  \right] \right. \nonumber \\
        && \qquad \qquad \qquad \left. -\frac{3}{6} \lambda_5 c_{\beta - \alpha}^2 \left( 2 s_{\beta - \alpha} - c_{\beta - \alpha}(t_{\beta}-t_{\beta}^{-1}) \right) \right]  \nonumber \\
    && + H^0 A^0 A^0 v \left[ \frac{1}{2v^2} \left[ c_{\beta-\alpha} m_H^2 + s_{\beta-\alpha}(t_\beta - t_\beta^{-1}) (m_H^2 -m_A^2) \right]\right. \nonumber \\
        && \qquad \qquad \qquad \left. -\frac{1}{2} \lambda_5 \left( s_{\beta - \alpha} (t_{\beta}-t_{\beta}^{-1}) + 2 c_{\beta - \alpha} \right) \right]   \nonumber \\
    && + h^0 A^0 A^0 v \left[ \frac{1}{2 v^2}\left[s_{\beta-\alpha}m_h^2 - c_{\beta-\alpha}\left(t_\beta - t_\beta^{-1} \right)\left(m_h^2 -m_A^2\right) \right] \right. \nonumber \\
        && \qquad \qquad \qquad \left. -\frac{1}{2} \lambda_5 \left(2 s_{\beta - \alpha} - c_{\beta - \alpha} (t_{\beta}-t_{\beta}^{-1})  \right) \right]\,.
\end{eqnarray}
We define the vertex Feynman rule for the three-scalar interaction $\phi_1 \phi_2 \phi_3$ as $-i v C_{\phi_1 \phi_2 \phi_3}$, where $C_{\phi_1 \phi_2 \phi_3}$ represents the appropriate term in the large square brackets multiplied by a symmetry factor $S=n!$ for $n$ identical scalars.\footnote{The \texttt{2HDMC} code returns the entire trilinear coupling $-i v C_{\phi_1 \phi_2 \phi_3}$ in units of GeV; this value should be divided by $v =246$~GeV and multiplied by $i$ to obtain our $C_{\phi_1 \phi_2 \phi_3}$.}

Expressing the couplings in the alternative physical basis allows us to easily isolate their dependence on $\lambda_5$.  This demonstrates that in a scenario in which the heavy Higgs masses and mixing angles have already been measured, these trilinear couplings can be used in a straightforward way to measure $\lambda_5$.  We therefore isolate the term proportional to $\lambda_5$ by defining the deviation of each trilinear coupling in the Z2HDM from its value in the corresponding U2HDM in the alternative physical basis as
\begin{align}
    \Delta C_{\phi_1 \phi_2 \phi_3} &\equiv C_{\phi_1 \phi_2 \phi_3}^{\rm Z2HDM} - C_{\phi_1 \phi_2 \phi_3}^{\rm U2HDM}=C_{\phi_1 \phi_2 \phi_3}(\lf) - C_{\phi_1 \phi_2 \phi_3}({\lf = 0})\,.
\end{align}

We first note that the term proportional to $\lambda_5$ is always accompanied by combinations of $s_{\beta-\alpha}$, $c_{\beta-\alpha}$, and $( t_\beta - t_\beta^{-1} )$.
As $| t_\beta^2 - t_\beta^{-2}| \le \max[t_\beta^2, t_\beta^{-2}]$, using Eq.~(\ref{eq:l5tanbound}) we can write
\begin{align}
    \left| \lambda_5 \left(t_\beta^2 - t_\beta^{-2} \right)\right| \le  \frac{8\pi}{3}    \implies \left| \lambda_5 \left(t_\beta - t_\beta^{-1}\right)\right| \le \frac{8\pi}{3\left(t_\beta + t_\beta^{-1}\right)} \le \frac{4\pi}{3}\,,
    \label{eq:l5depincoupl}
\end{align}
where in the last step we used $\min[t_\beta+t_\beta^{-1}] = 2$.  This shows that even the terms that appear enhanced at large $\tb$ are bounded by the theoretical constraint on $|\tb^2 \lambda_5|$, so that we need not worry about a $\tb$ enhancement counterbalancing a $\cba$ suppression.  We can then examine the behaviour of these trilinear coupling deviations near the alignment limit, $\cba \to 0$:
\begin{eqnarray}
    \Delta C_{H^0H^0H^0} &\to& -3 \lambda_5 (\tb - \tb^{-1}), \nonumber \\
    \Delta C_{H^0A^0A^0}, \Delta C_{H^0H^+H^-} &\to& -\lambda_5(\tb - \tb^{-1}),  \nonumber \\
    \Delta C_{h^0A^0A^0}, \Delta C_{h^0H^0H^0}, \Delta C_{h^0H^+H^-} &\to& -2 \lambda_5, \nonumber \\
    \Delta C_{h^0h^0H^0}, \Delta C_{h^0h^0h^0} &\to& 0.
\end{eqnarray}
The first obvious feature is that the trilinear Higgs couplings involving $h^0h^0h^0$ and $h^0h^0H^0$ become independent of $\lambda_5$ in the alignment limit; the $\lambda_5$ dependence of these couplings is suppressed by $\cba^2$ and $\cba$, respectively.  We therefore focus on the trilinear couplings involving two or more heavy Higgs bosons.

In Fig.~\ref{fig:Couple-tanb} we plot $\Delta C_{H^0 H^0 H^0}$ (orange) and $\Delta C_{h^0 A^0 A^0}$ (black) computed in the full U2HDM+$\lambda_5$ scan as a function of $\lf$.  For clarity, we divide the points into two panels based on a critical value of $\tb$ for which the slope of $\Delta C_{H^0 H^0 H^0}$ in the alignment limit becomes equal to that of $\Delta C_{h^0 A^0 A^0}$, i.e., $\tb = \left(1+\sqrt{10}\right)/3 \simeq 1.387$. For larger $\tb$, $C_{H^0 H^0 H^0}$ has a stronger dependence on the value of $\lf$ (i.e., a more negative slope in the plot) than $C_{h^0 A^0 A^0}$.  Note also the restriction on the maximum $\lambda_5$ value at larger $\tb$, which is already apparent in the right panel of Fig.~\ref{fig:Couple-tanb}.  The behaviour of the other couplings involving three heavy Higgs bosons, $\Delta C_{H^0A^0A^0}$ and $\Delta C_{H^0H^+H^-}$, is similar to that of $\Delta C_{H^0H^0H^0}$, but with one-third the sensitivity to $\lambda_5$ due to the smaller symmetry factor.

\begin{figure}[!t]
    \centering
    \includegraphics[width=0.48\linewidth]{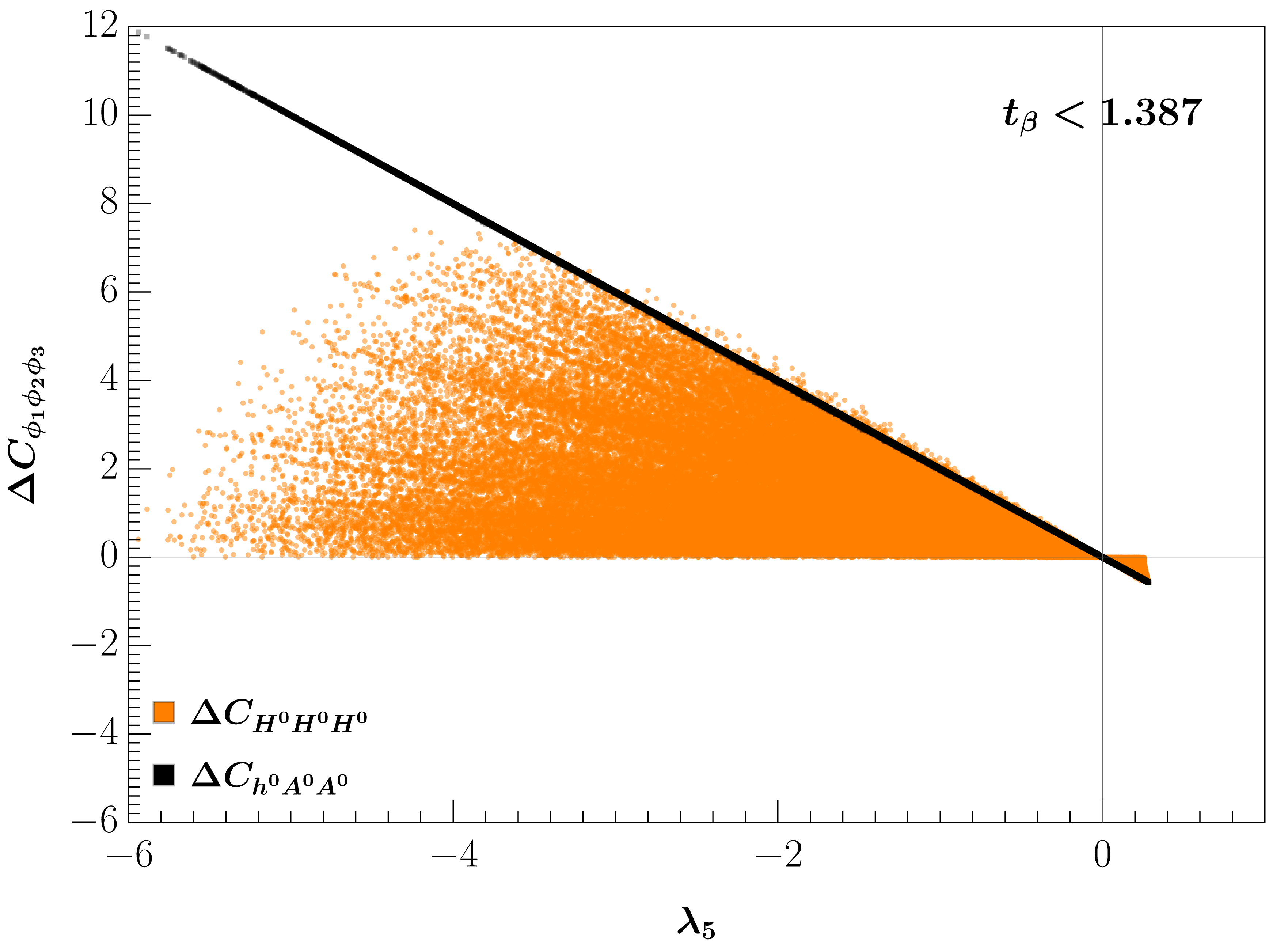}
    \includegraphics[width=0.48\linewidth]{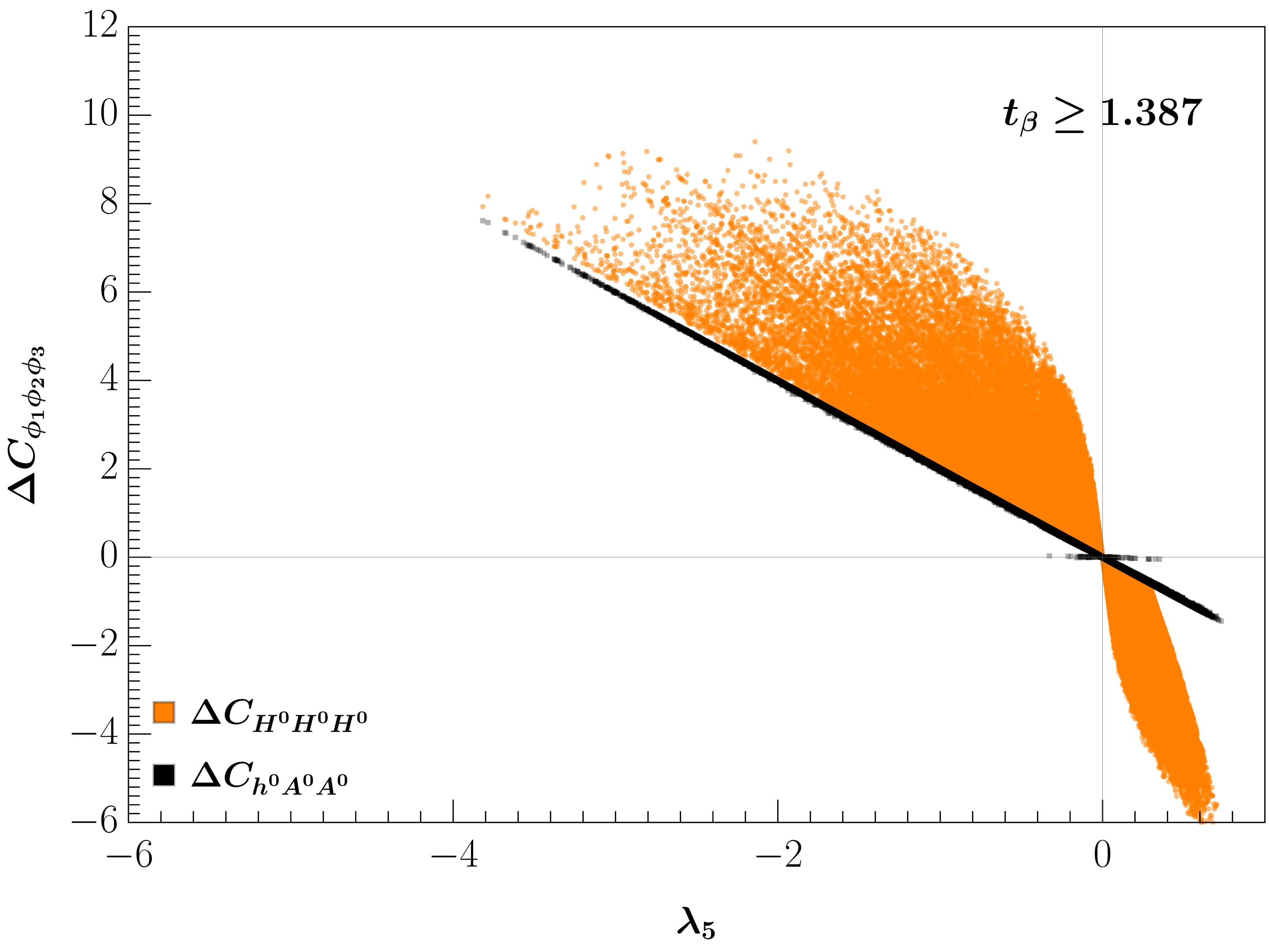}
    \caption{Deviations $\Delta C_{H^0H^0H^0}$ (orange) and $\Delta C_{h^0A^0A^0}$ (black) of the trilinear Higgs couplings from their $\lambda_5 = 0$ values as a function of $\lambda_5$ in the Type-II U2HDM+$\lambda_5$ scan for $\tb<1.387$ ({\it left}) and $\tb\ge 1.387$ ({\it right}) (see text for details).}
    \label{fig:Couple-tanb}
\end{figure}

In Fig.~\ref{fig:absCoupleDifferencesba} we plot the other two trilinear couplings involving $h^0$ and two heavy Higgs bosons, $\Delta C_{h^0H^+H^-}$ ({\it left}) and $\Delta C_{h^0H^0H^0}$ ({\it right}).  The behaviour of the bulk of the points (shown in orange) is very similar to that of $\Delta C_{h^0A^0A^0}$ shown in black in Fig.~\ref{fig:Couple-tanb}, as expected from the fact that these three coupling deviations become identical in the alignment limit.

We find deviations of trilinear couplings from their U2HDM values as large as $\sim 12$ for the largest allowed $\lambda_5$ values.  For comparison, the allowed ranges of these couplings in our U2HDM scan are 
\begin{eqnarray}
    &&C_{h^0H^0H^0} \in (-0.19,15.6), \qquad
    C_{h^0A^0A^0} \in (0.26,15.2), \nonumber \\
    &&C_{h^0H^+H^-} \in (-1.6,3.3), \qquad \ \
    C_{H^0H^0H^0} \in (-2.8,10),
\end{eqnarray}
and in the Z2HDM the upper limit becomes $\sim 16$.  These $\lambda_5$-dependent coupling deviations thus represent an $\mathcal{O}(1)$ relative deviation from the couplings in the $\lambda_5 = 0$ limit.\footnote{For comparison, Ref.~\cite{Arco:2022xum} found the range accessible by $C_{h^0H^0H^0}$, $C_{h^0A^0A^0}$, and $C_{h^0H^+H^-}$ in the full Z2HDM without the mass spectrum constrained to match the U2HDM to be between $\sim -1$ and $\sim 32$, using the unitarity bound $|a_0| \leq 1$~\cite{Arco:2020ucn}; with our more stringent choice of unitarity bound $|{\rm Re}\, a_0| \leq 1/2$ this upper limit becomes $\sim 16$.}

\begin{figure}[!t]
    \centering
    \includegraphics[width=0.48\linewidth]{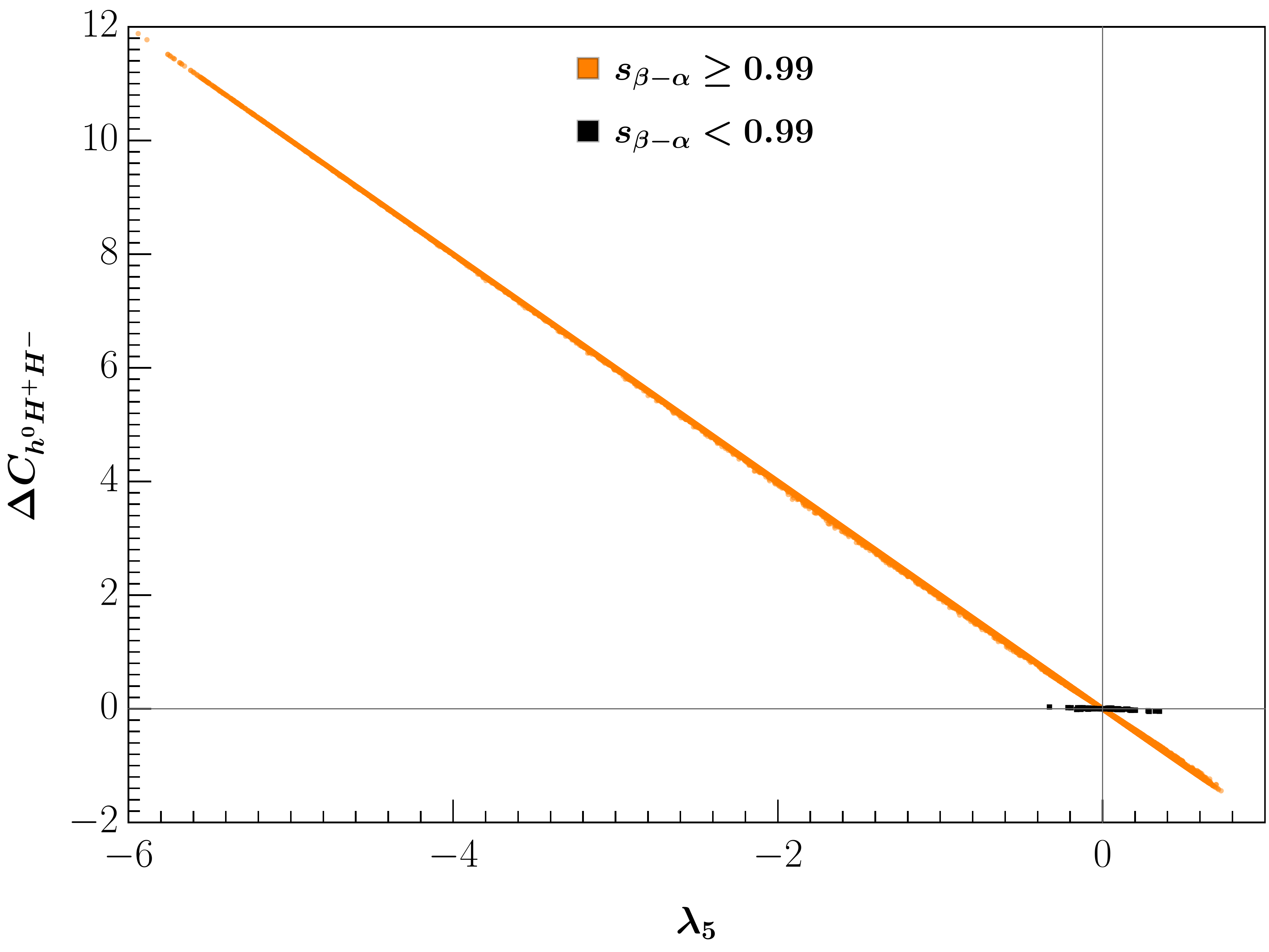}
    \includegraphics[width=0.48\linewidth]{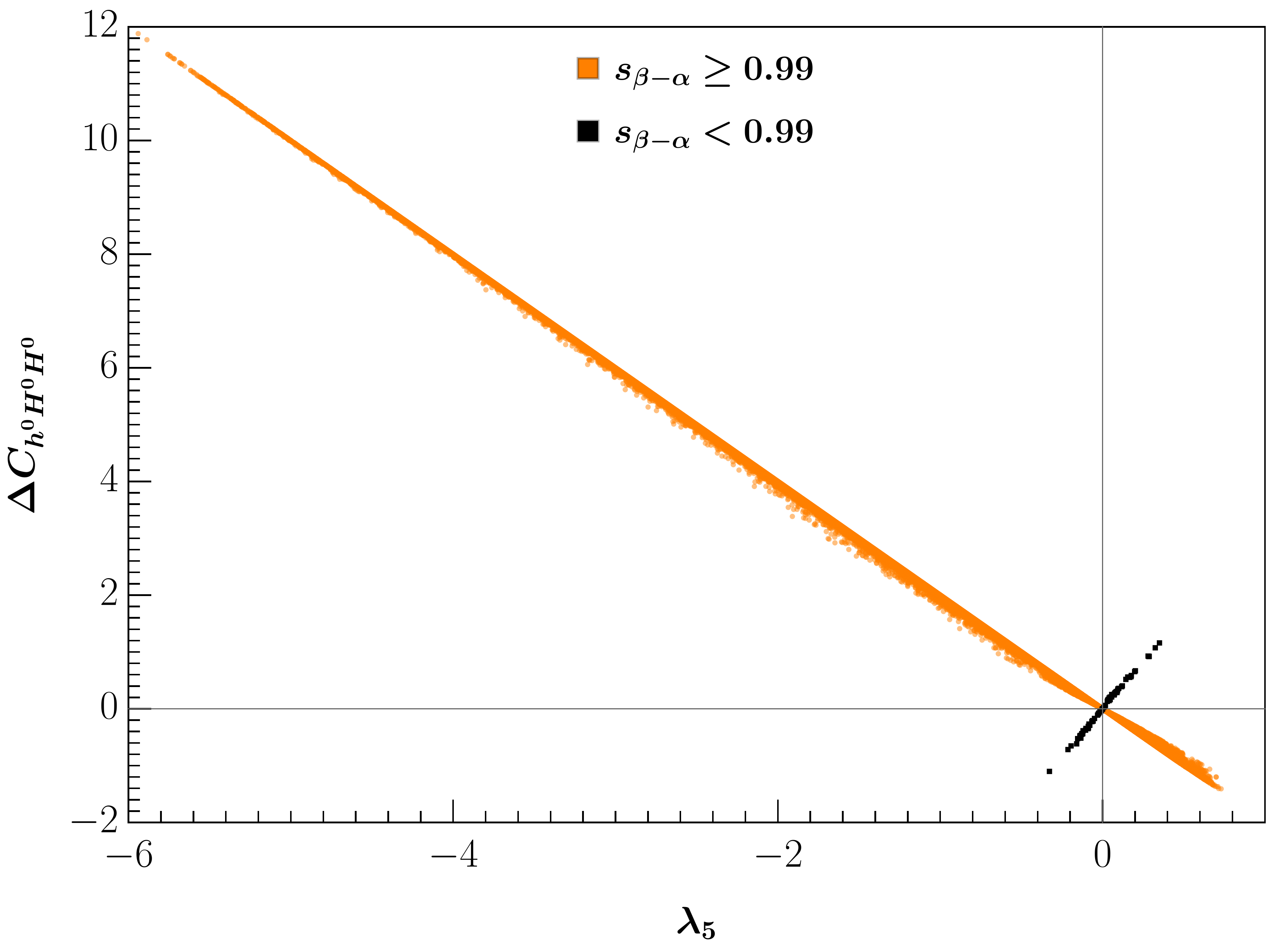}
    \caption{Deviations $\Delta C_{h^0H^+H^-}$ ({\it left}) and $\Delta C_{h^0H^0H^0}$ ({\it right}) of the trilinear Higgs couplings from their $\lambda_5 = 0$ values as a function of $\lambda_5$ in the Type II U2HDM+$\lambda_5$ scan. The orange points have $s_{\beta-\alpha}>0.99$ (i.e., $\cba \lesssim 0.14$), as satisfied by the bulk of our scan points, and the black points have $s_{\beta-\alpha}<0.99$ corresponding to the wrong-sign Yukawa region.}
    \label{fig:absCoupleDifferencesba}
\end{figure}

We finally comment on the wrong-sign Yukawa region.  The small number of points in this region are shown in black in Fig.~\ref{fig:absCoupleDifferencesba}; they also appear in the right panel of Fig.~\ref{fig:Couple-tanb} as the small line of black points with $\Delta C_{h^0A^0A^0} \simeq 0$ for small values of $\lf$.  Using the explicit expression for $\kappa_d$ for Type-II Yukawa couplings from Table~\ref{tab:light scalar-fermion coupling}, we can rewrite the trilinear coupling deviations involving one $h^0$ and two heavy Higgs bosons as
\begin{eqnarray}    
    \Delta C_{h^0A^0A^0}&=& \Delta C_{h^0H^+H^-}= -\lambda_5 \left(\kappa_{d} + s_{\beta-\alpha} +  c_{\beta-\alpha}t_\beta^{-1}\right), \nonumber \\
    \Delta C_{h^0H^0H^0}&=& -\lambda_5 \sba \left[ -4 + 3 s_{\beta-\alpha}\left(\kappa_d + s_{\beta-\alpha} +c_{\beta-\alpha}t_{\beta}^{-1} \right)\right]. 
\end{eqnarray}
In the wrong-sign Yukawa region we have $\kappa_{d}\approx -1$, and we saw in Fig.~\ref{fig:scanU1Z2cba} that this region appears when $\cba \lesssim 0.45$ and $\tb \gtrsim 4$.  This means that the wrong-sign Yukawa region has $\sba \gtrsim 0.89$ and $\cba\tb^{-1} \lesssim 0.11$.  We thus see that for points in the wrong-sign Yukawa region, the slope of $\Delta C_{h^0 A^0 A^0}$ and $\Delta C_{h^0 H^+ H^-}$ versus $\lf$ should be close to zero, while that of $\Delta C_{h^0 H^0 H^0}$ should be around $+4$. These expectations are roughly consistent with the $\lambda_5$ dependence of the points from the wrong-sign Yukawa region shown in the right panel of Fig.~\ref{fig:Couple-tanb} (small horizontal line of black points at small $\lambda_5$) and in Fig.~\ref{fig:absCoupleDifferencesba} (black points).  This highlights the importance of excluding (or confirming) the wrong-sign Yukawa region before Higgs trilinear couplings are used to determine $\lambda_5$.

%%%%%%%%%%%%%%%%%%%%%%%%%%%%%%%%%%%%%%%%%%%
\subsubsection{Deviation from the alignment limit in the U2HDM trilinear couplings}

The extraction of $\lambda_5$ from trilinear Higgs couplings described in the previous subsection relies on the measurement of the deviations of these couplings from their values predicted in the U2HDM (i.e., with $\lambda_5 = 0$) based on measurements of the Higgs masses and mixing angles.  Clearly, a sufficiently accurate prediction of these U2HDM couplings is necessary for this procedure to work.  Here we point out that the trilinear Higgs couplings in the U2HDM are fairly sensitive to the precise value of $\cba$, even close to the alignment limit $\cba \to 0$.\footnote{The previous phenomenological analysis of the U2HDM in Ref.~\cite{Bhattacharyya:2013rya} was done assuming $\cba = 0$.  We note also that $C_{h^0h^0H^0} \to 0$ in the exact alignment limit.}  This is due to the fact that in most of these couplings, the term linear in $\cba$ multiplies a factor $M^2/v^2$ where $M$ is the mass of one of the heavy Higgs bosons, so that even in the decoupling limit $\cba \sim \mathcal{O}(v^2/m_A^2)$~\cite{Gunion:2002zf} this term remains of order one.\footnote{In the scenario of alignment without decoupling, in which $\cba$ is very small but the additional Higgs bosons remain relatively light, this term linear in $\cba$ becomes less important.}  

In order to quantify this effect, we define the deviation from alignment of the trilinear scalar couplings in the U2HDM according to
\begin{align}
    \Delta C^{\prime}_{\phi_1 \phi_2 \phi_3} \equiv C_{\phi_1 \phi_2 \phi_3}^{\rm U2HDM}(\cba) - C_{\phi_1 \phi_2 \phi_3}^{\rm U2HDM}(\cba =0)\,.
\end{align}
In Fig.~\ref{fig:relCoupleAlign}, we plot $\Delta C^{\prime}_{h^0 H^+H^-}$ and $\Delta C^{\prime}_{H^0 H^0 H^0}$ for the U2HDM scan with Type-II Yukawa couplings as a function of $\tb$.\footnote{For $\Delta C^{\prime}_{h^0H^+H^-}$, about 4\% of the scan points yield negative values, with the most negative of them being around $-0.015$; we plot only the positive values.  For $\Delta C^{\prime}_{H^0H^0H^0}$, all scan points are positive definite.} For $\tb \lesssim 2$, we find $\Delta C^{\prime}_{h^0 H^+ H^-} \lesssim 1$, so that we expect the uncertainty introduced from the deviation from alignment to be manageable if $\lambda_5$ is not too small.  The results for $\Delta C^{\prime}_{h^0 H^0 H^0}$ and $\Delta C^{\prime}_{h^0 A^0 A^0}$ are numerically very similar, since in the limit $m_H \simeq m_A$ they all contain the same term linear in $\cba$, $\Delta C^{\prime}_{h^0 \phi \phi} \simeq \cba (\tb - \tb^{-1})(m_A^2 - m_h^2)/v^2$.  The $\tb$ dependence of this term causes the deviation from the alignment value to grow as $\tb$ increases.  Fortunately, the deviation in the $h^0$ couplings to down-type quarks and charged leptons in the Type-II 2HDM also goes like $\tb\cba$ (see Table~\ref{tab:light scalar-fermion coupling}), so that a more accurate measurement of $\cba$ from $h^0$ coupling measurements becomes easier as $\tb$ grows.

\begin{figure}[!t]
    \centering 
    \includegraphics[width=0.48\linewidth]{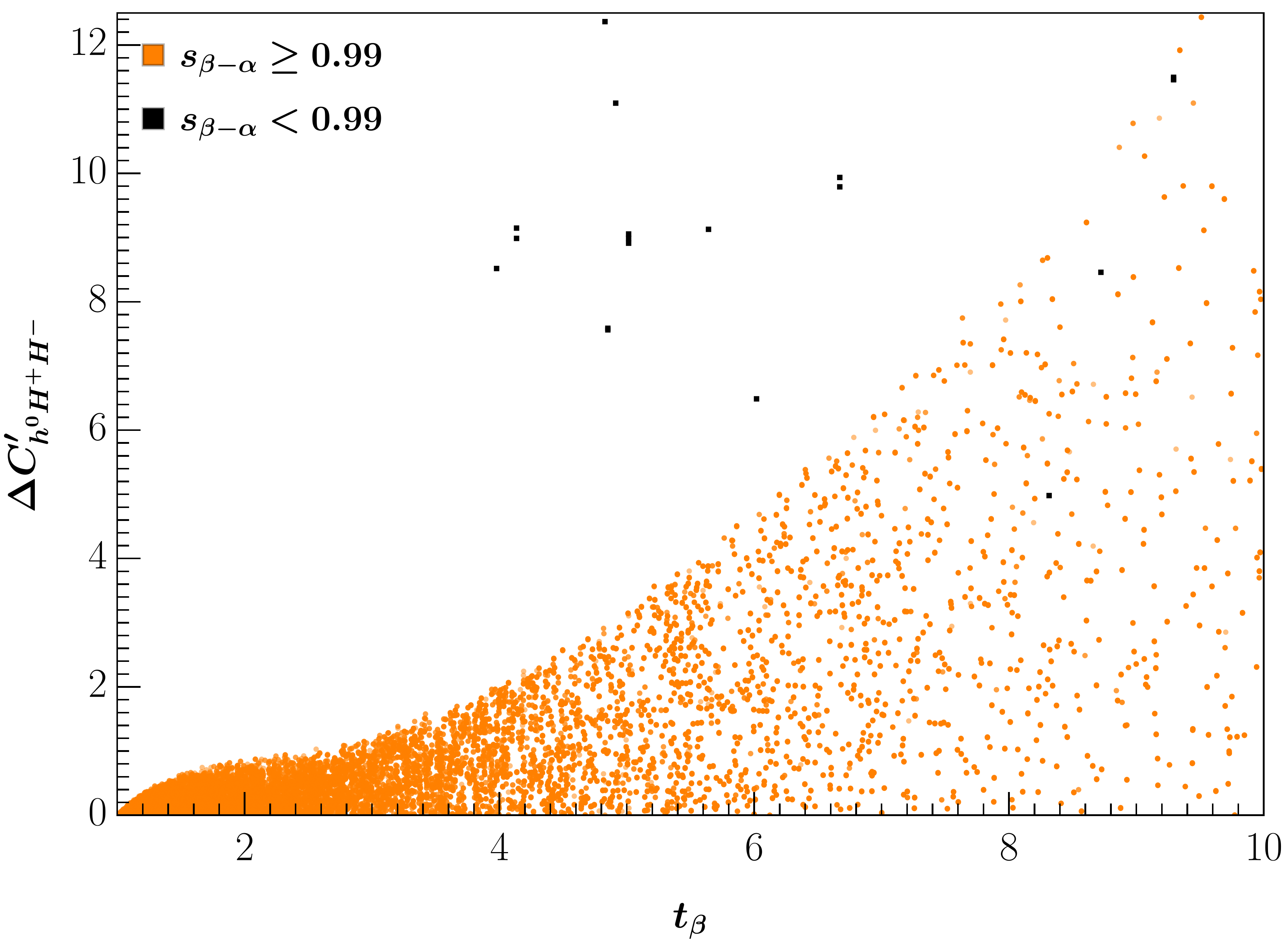}
    \includegraphics[width=0.48\linewidth]{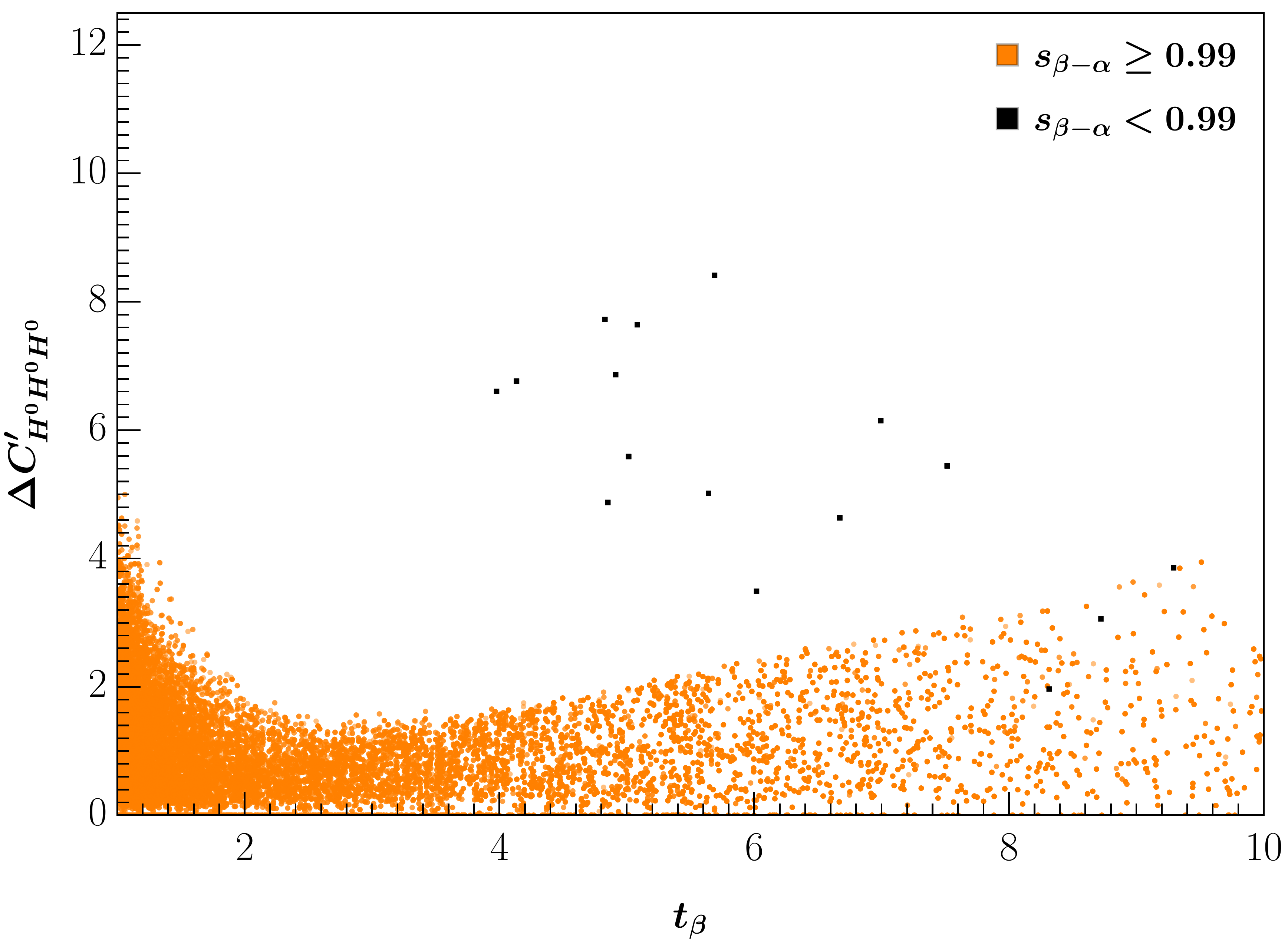}
    \caption{Deviation from alignment of the trilinear Higgs couplings $\Delta C^{\prime}_{h^0H^+H^-}$ ({\it left}) and $\Delta C^{\prime}_{H^0H^0H^0}$ ({\it right}) with respect to $t_\beta$ for the U2HDM with Type-II Yukawa couplings. The orange points have $s_{\beta-\alpha}>0.99$ (i.e., $\cba \lesssim 0.14$), as satisfied by the bulk of our scan points, and the black points have $s_{\beta-\alpha}<0.99$ corresponding to the wrong-sign Yukawa region. }
    \label{fig:relCoupleAlign} 
\end{figure}

The deviation from alignment in $\Delta C^{\prime}_{H^0H^0H^0}$ depends less strongly on $\tb$, and remains below about 4 for $1.2 \lesssim \tb < 10$.  In this case the term linear in $\cba$ goes like $3\cba m_A^2/v^2$ in the limit $m_H \simeq m_A$ (which holds at larger $\tb$); the deviations $\Delta C^{\prime}_{H^0H^+H^-}$ and $\Delta C^{\prime}_{H^0A^0A^0}$ have the same leading contribution but without the factor of 3 (which comes from the symmetry factor).  For these couplings the $\tb$ dependence comes mainly from terms of order $\cba^2$.  We note that the leading dependence of this coupling on $\lambda_5$ and $\cba$ is linearly independent from the corresponding dependence of the couplings involving $h^0H^0H^0$, $h^0A^0A^0$, and $h^0H^+H^-$, so that a combined fit of these couplings can be expected to reduce the effect of $\cba$ uncertainties.

%%%%%%%%%%%%%%%%%%%%%%%%%%%%%%%%%%%%%%%%%%%%%
\section{Conclusion}\label{sec:res}

In this paper we studied the phenomenological differences between the 2HDM with a softly-broken $\uo$ symmetry in the scalar potential (U2HDM) and the one with a softly-broken $\zt$ symmetry (Z2HDM). We highlighted the known restriction on the mass splitting $m_H - m_A$ in the U2HDM and described how it can be used as a measure of the $\uo$-breaking parameter $\lambda_5$ at large $\tan\beta$, thereby distinguishing the two models.  We also examined for the first time the trilinear Higgs couplings, which provide direct access to $\lambda_5$ at low $\tan\beta$, where the mass spectrum loses much of its distinguishing power.  We showed that the strongest parametric sensitivity to $\lambda_5$ appears in couplings involving at least two heavy Higgs bosons.  We also highlighted the importance of a precise measurement of a nonzero $\cos(\beta-\alpha)$, even when this parameter is known from $h^0$ coupling measurements to be small.  This analysis was facilitated by our introduction of an \emph{alternative physical basis}, comprising the parameters $v$, $m_h$, $m_H$, $m_A$, $m_{H^{\pm}}$, $\tan\beta$, $\cos(\beta-\alpha)$, and $\lambda_5$, to parameterize the Z2HDM.

%%%%%%%%%%%%%%%%%%%%%%%%%%%%%%%%%%%%%%%%%%%%
\acknowledgments

HEL thanks Shinya Kanemura, Carlos Henrique de Lima, Rui Santos, and Daniel Stolarski for helpful conversations. We also thank the Algonquin Anishinaabeg nation on whose traditional and unceded territory this work was performed.
This work was supported by the Natural Sciences and Engineering Research Council of Canada (NSERC) grants SAPIN-2019-00043 and SAPIN-2025-00027. DV acknowledges support from the Canada First Research Excellence Fund through the Arthur B. McDonald Canadian Astroparticle Physics Research Institute.  TA was also supported by an NSERC Undergraduate Student Research Award.
BL was also supported by the Carleton University Faculty of Science Black and Indigenous Summer Research Internship.  No generative artificial intelligence was used in this work.

%%%%%%%%%%%%%%%%%%%%%%%%%%%%%%%%%%%%%%%%%%%%
\appendix

%-------------------------------------------------------------------------------------------------
\section{Translation among scalar potential notations in the literature}
\label{app:translation}

In Table~\ref{tab:translation} we give a translation between the usual 2HDM parameter definitions established by Gunion and Haber~\cite{Gunion:2002zf}, which we have used in this paper, to those of Bhattacharyya et al.~\cite{Bhattacharyya:2013rya} who followed the older convention of the {\it Higgs Hunter's Guide}~\cite{Gunion:1989we}.  

\begin{table}
\centering
\begin{tabular}{c|c||c|c}
\hline\hline
This paper & Ref.~\cite{Bhattacharyya:2013rya} & This paper & Ref.~\cite{Bhattacharyya:2013rya} \\
\hline
$m^2_{11}$ & $-(v_1^2 \lambda_1 + v^2 \lambda_3)$ & $\lambda_2$ & $2(\lambda_2 + \lambda_3)$ \\
$m^2_{22}$ & $-(v_2^2 \lambda_2 + v^2 \lambda_3)$ & $\lambda_3$ & $2\lambda_3 + \lambda_4$ \\
$m^2_{12}$ & $\frac{1}{2} (v_1 v_2 \lambda_5)$ & $\lambda_4$ & $\frac{1}{2} (\lambda_5 + \lambda_6 - 2 \lambda_4)$ \\
$\lambda_1$ & $2 (\lambda_1 + \lambda_3)$ & $\lambda_5$ & $\frac{1}{2}(\lambda_5 - \lambda_6)$ \\
\hline \hline
\end{tabular}
\caption{\label{tab:translation} Parameter definitions used in this paper compared to those of Bhattacharyya et al.~\cite{Bhattacharyya:2013rya}.}
\end{table}

\section{Eigenvalues of the two-to-two scalar scattering matrix}\label{app:eigenvalues}

Here we collect the eigenvalues of the $S$-matrix for the scalar scattering amplitudes relevant for determining the perturbative unitarity constraints in terms of the barred notation of Eq.~\eqref{eq:bared couplings}.  The eigenvalues in terms of the unbarred couplings can be found in Appendix~A of Ref.~\cite{Branco:2011iw}; we have set $\lambda_6 = \lambda_7 = 0$.
\begin{eqnarray}
    {a_{\pm}} &=& {\frac{3}{2}\left(\bar\lambda_{1}+\bar\lambda_{2}-\lambda_{5}\left(t_{\beta}^{2}+t_{\beta}^{-2}\right)\right)\pm\sqrt{\frac{9}{4}\left(\bar\lambda_{1}-\bar\lambda_{2}+\lambda_{5}\left(t_{\beta}^{-2}-t_{\beta}^{2}\right)\right)^{2}+\left(2\bar\lambda_{3}-\bar\lambda_{4}-3\lambda_{5}\right)^{2}}}\nonumber\\
    {b_{\pm}} &=& {\frac{1}{2}\left(\bar\lambda_{1}+\bar\lambda_{2}-\lambda_{5}\left(t_{\beta}^{2}+t_{\beta}^{-2}\right)\right)\pm\frac{1}{2}\sqrt{\left(\bar\lambda_{1}-\bar\lambda_{2}+\lambda_{5}\left(t_{\beta}^{-2}-t_{\beta}^{2}\right)\right)^{2}+4\left(\bar\lambda_{4}+\lambda_{5}\right)^{2}}}\nonumber\\
    {c_{\pm}} &=& {\frac{1}{2}\left(\bar\lambda_{1}+\bar\lambda_{2}-\lambda_{5}\left(t_{\beta}^{2}+t_{\beta}^{-2}\right)\right)\pm\frac{1}{2}\sqrt{\left(\bar\lambda_{1}-\bar\lambda_{2}+\lambda_{5}\left(t_{\beta}^{-2}-t_{\beta}^{2}\right)\right)^{2}+4\lambda_{5}^{2}}} \nonumber\\
    {e_{1}} &=& {\bar\lambda_{3}+2\bar\lambda_{4}-2\lambda_{5}} \nonumber\\
    {e_{2}} &=& {\bar\lambda_{3}-2\lambda_{5}}\nonumber\\
    {f_{1}} &=& {\bar\lambda_{3}+\bar\lambda_{4}}\nonumber\\
    {f_{+}} &=& {\bar\lambda_{3}+2\bar\lambda_{4}+4\lambda_{5}}\nonumber \\
    {f_{-}} &=& {\bar\lambda_{3}}\nonumber\\
    {p_{1}} &=& {\bar\lambda_{3}-\bar\lambda_{4}-2\lambda_{5}}
\end{eqnarray}

\bibliographystyle{JHEP}
\bibliography{refs}

\end{document}